\documentclass[a4paper,fleqn,12pt]{cas-sc}
\usepackage{soul,xcolor}
\sethlcolor{cyan} 

\usepackage[numbers]{natbib}
\usepackage{amsmath}
\usepackage{longtable}
\usepackage{braket}
\usepackage{datetime2}

\usepackage{url}       \usepackage{etoolbox}  \usepackage{hyperref}  \makeatletter
\providecommand{\doi}[1]{\space\href{https://doi.org/#1}{\path{#1}}}
\makeatother

\ExplSyntaxOn
\cs_set:Npn \__first_footerline: {}
\ExplSyntaxOff

\begin{document}
\let\WriteBookmarks\relax
\def\floatpagepagefraction{1}
\def\textpagefraction{.001}

\shorttitle{Energy transfer of Sm$^{3+}$ in fluoride hosts}

\shortauthors{P.\ Chanprakhon et al.}

\title [mode = title]{\texorpdfstring{Structure-dependent energy transfer of Sm$^{3+}$ in fluoride hosts: A comparative study of K$_2$YF$_5$, LiYF$_4$, and KY$_3$F$_{10}$}{Structure-dependent energy transfer of Sm3+ in fluoride hosts: A comparative study of K2YF5, LiYF4, and KY3F10}}

\author[1,2]{Pakwan Chanprakhon}[orcid=0000-0002-0343-8732]
\credit{Investigation, Formal analysis, Writing - original draft}
\author[1,2]{Jamin L. B. Martin}[orcid=0000-0002-7204-231X]
\credit{Conceptualisation, Software, Formal analysis, Investigation, Writing - review and editing}
\author[1,2]{Michael F. Reid}[orcid=0000-0002-2984-9951]
\cormark[1]
\credit{Conceptualisation, Investigation, Supervision, Writing - review and editing}
\ead{mike.reid@canterbury.ac.nz}
\author[1,2]{Jon-Paul R. Wells}[orcid=0000-0002-8421-6604]
\cormark[1]
\credit{Supervision, Writing - review and editing, Resources, Funding Acquisition, Project Administration}
\ead{jon-paul.wells@canterbury.ac.nz}

\affiliation[1]{organization={School of Physical and Chemical Sciences, University of Canterbury},
      addressline={PB4800, Christchurch 8140, New Zealand}}

\affiliation[2]{organization={Dodd-Walls Centre for Photonic and Quantum Technologies},
      addressline={New Zealand}}

\cortext[1]{Corresponding authors}

\begin{abstract}
      Energy-transfer dynamics in Sm$^{3+}$-doped fluoride materials are strongly influenced by the host lattice through its control of dopant--dopant separations and local symmetry. Here, we compare three fluoride hosts, K$_2$YF$_5$,  LiYF$_4$, and  KY$_3$F$_{10}$ at nominal Sm$^{3+}$ concentrations of 1\%--10\%, using time-resolved fluorescence spectroscopy.

      All systems exhibit non-exponential decay. This decay is modelled in terms of cross-relaxation between Sm$^{3+}$ ions using a statistical model of possible donor--acceptor arrangements.
      The model shows that the resolved millisecond-timescale decay is dominated by arrangements without occupied acceptor sites within 4.5~\AA\ of the donor, whereas arrangements containing acceptors within this distance have rapid decay components on microsecond timescales.
      K$_2$YF$_5$ shows slower transfer and lower efficiency, while  LiYF$_4$ and KY$_3$F$_{10}$ exhibit progressively faster dynamics.

      We also compare the results with the continuum Inokuti--Hirayama (IH) model and an IH model with an added hopping term. These comparisons do not uniquely identify a microscopic interaction mechanism, but across the three hosts, the results indicate that cross-relaxation reflects both the distribution of acceptor sites and host-dependent effective coupling strengths.

\end{abstract}


\maketitle

\section{Introduction}

Lanthanide-doped materials are widely studied due to their unique photophysical properties arising from 4f--4f transitions, including sharp emission lines and long-lived excited states. These characteristics underpin a wide range of applications, including lighting, lasers, sensing, and biomedical imaging~\cite{hao2013sensing,zhao2016design,Dong2015,Bouzigues2011}.
In these materials, energy-transfer processes between dopant ions are strongly influenced by the host lattice, particularly when closely spaced 4f levels enable efficient ion--ion interactions. Among available host materials, fluorides are especially attractive because their low phonon energies suppress non-radiative relaxation and enhance luminescence efficiency~\cite{silva2005vibrational,tuyen2020k2yf5,gusowski2006crystal,sytsma1990decay,xiao2019investigation}. Their chemical stability and optical transparency also make them ideal systems for investigating fundamental lanthanide photophysics.

The photoluminescence of Sm$^{3+}$ is characterised by intense orange--red emission arising from transitions between the $^4$G$_{5/2}$ level and the $^6$H$_J$ multiplets, with the $^4$G$_{5/2} \rightarrow ^6$H$_{7/2}$ transition dominating the fluorescence spectrum. Recent demonstrations of Sm$^{3+}$-based lasers in fluoride hosts further highlight its potential as a gain medium \cite{demaimay2024orange,kaneda2025,baillard2023,Demaimay2025}.

Sm$^{3+}$-doped materials exhibit efficient cross-relaxation between neighbouring dopant ions, enabled by small energy gaps between multiplets, which result in multiple near-resonant energy-transfer pathways.
In this process, energy is transferred from an excited donor ion to a nearby ground-state acceptor, strongly influencing fluorescence intensity and decay behaviour.
The efficiency of this transfer is governed by multipolar interactions, including dipole--dipole, dipole--quadrupole, and quadrupole--quadrupole coupling, depending on interionic distance and local symmetry. Consequently, variations in crystal structure can significantly affect both the probability and mechanism of energy transfer.

Despite extensive studies of Sm$^{3+}$ luminescence in individual fluoride hosts, systematic comparisons across structurally distinct systems under a unified experimental and modelling framework remain limited. In particular, the relationship between crystal structure, dopant distribution, and energy-transfer dynamics is not yet fully understood. Furthermore, most previous studies have used continuum models to describe energy transfer, which do not capture the discrete nature of dopant distributions~\cite{khaidukov2021study,Yamaga2012resonant}.

Here, we investigate the energy-transfer dynamics of Sm$^{3+}$ ions in K$_2$YF$_5$, LiYF$_4$, and KY$_3$F$_{10}$ at nominal concentrations of 1\%--10\%.
Sm$^{3+}$ cross-relaxation in K$_2$YF$_5$, LiYF$_4$, and KY$_3$F$_{10}$ has been investigated previously, although under different experimental and modelling conditions.
Cross-relaxation has been studied in bulk K$_2$YF$_5$ \cite{khaidukov2021study} and LiYF$_4$ \cite{Yamaga2012resonant} using continuum models, with the LiYF$_4$ study also considering energy migration.
We have examined cross-relaxation in KY$_3$F$_{10}$ nanoparticles using a statistical model of donor--acceptor arrangements \cite{martin2023dipole}, while spectroscopic properties of Sm$^{3+}$ in these hosts have also been reported previously \cite{chanprakhon2025,Duffy1999LiYF4Growth,Wells1999LiYF4EPR,Wells1999KY3F10SiteSelective,Wells2000LiYF4KY3F10Comparison}.
Our measurements were performed at 10~K, where multiphonon non-radiative relaxation is strongly suppressed, simplifying the interpretation of cross-relaxation processes in the fluorescence decay.

By combining time-resolved fluorescence spectroscopy with a statistical model of possible donor--acceptor arrangements, we directly compare energy-transfer behaviour across these materials.
We compare this discrete-site model with continuum
Inokuti--Hirayama descriptions, with and without an added hopping term.
This approach allows us to separate the role of crystal structure through its influence on dopant separations and coordination environments and the host-dependent effective coupling strengths.

\section{Materials and methods}
\subsection{Synthesis and characterisation of K$_2$YF$_5$, LiYF$_4$, and KY$_3$F$_{10}$:Sm$^{3+}$}

In this study, K$_2$YF$_5$, LiYF$_4$, and KY$_3$F$_{10}$ were synthesised using solution-based methods. K$_2$YF$_5$ and KY$_3$F$_{10}$ were prepared hydrothermally, whereas LiYF$_4$ was prepared solvothermally. Dopant concentrations were set to 1 mol\%, 2.5 mol\%, 5 mol\%, and 10 mol\%, following previously reported procedures \cite{Bian2019,xue2013size,zhang2010hydrothermal,martin2021zeeman}.

\subsubsection{K$_2$YF$_5$}

To prepare the K$_2$YF$_5$ samples, 56.25 mmol of KOH was dissolved in 7.5 mL of deionised water and mixed with a solution containing 120 mmol of KF. Subsequently, 25 mL of ethanol and 25 mL of oleic acid were added, and the mixture was stirred for 10 minutes. Separately, Y(NO$_3$)$_3 \cdot$6H$_2$O and $x$ mol\% Sm(NO$_3$)$_3 \cdot$6H$_2$O were dissolved in 10 mL of deionised water and added to the reaction mixture, followed by stirring until a homogeneous solution was obtained. The total amount of Y(NO$_3$)$_3$ and Sm(NO$_3$)$_3$ precursors was 3 mmol. The resulting solution was transferred to a 100 mL Teflon-lined autoclave and heated at 220$^\circ$C for 24 hours. After cooling to room temperature, the product was collected and washed several times using ethanol and deionised water alternately, employing centrifugation between each washing step.

\subsubsection{LiYF$_4$}
To synthesise LiYF$_4$, 50 mmol of LiOH was mixed with 30 mL of oleic acid, 20 mL of ethanol, and 8 mL of deionised water. Subsequently, 4 mL of a 0.5 M solution containing Y(NO$_3$)$_3$ and $x$ mol\% Sm(NO$_3$)$_3$ was added to the mixture, followed by stirring for 1 hour. Afterwards, 8 mL of 1 M NH$_4$F was added dropwise to the solution. The final mixture was transferred to a 100 mL Teflon-lined autoclave and heated at 180 $^\circ$C for 12 hours. After cooling to room temperature, the product was collected and washed following the same procedure as above.

\subsubsection{KY$_3$F$_{10}$}
To prepare the KY$_3$F$_{10}$ samples, 5 mmol of KF was dissolved in 25 mL of deionised water. A separate solution containing 1 mmol of Y(OAc)$_3 \cdot x$H$_2$O and $x$ mol\% Sm(OAc)$_3$, prepared in 10 mL of deionised water, was then added to the KF solution. The mixture was stirred for 20 minutes. Subsequently, 1 g of polyvinylpyrrolidone (PVP) was added, and the mixture was stirred until a homogeneous solution was obtained. The resulting solution was transferred to a 100 mL Teflon-lined autoclave and heated at 200 $^\circ$C for 6 hours. After cooling to room temperature, the product was collected and washed following the same procedure as above.

\subsection{Characterisation}

X-ray diffraction (XRD) measurements were performed using a RIGAKU 3 kW SmartLab diffractometer operating at 40 kV and 30 mA. Data were collected over a 2$\theta$ range of 5 to 65$^\circ$. Morphological analysis was conducted using scanning electron microscopy (SEM) with JEOL JSM-IT300LV and Tescan Clara instruments.
Particle sizes were measured manually from SEM images using ImageJ. For each host, 100 particles were measured from one SEM image. Particle size was defined as the maximum end-to-end dimension of each particle. The reported values are the mean and standard deviation.

\subsection{Fluorescence measurements}

Excitation spectra, fluorescence spectra, and fluorescence decay curves were measured at 10~K. The samples were mounted on a copper holder and cooled using a Janis closed-cycle cryostat. Excitation was provided by a PTI wavelength-tunable pulsed dye laser with Coumarin C540A dye. Fluorescence was detected using a Peltier-cooled Hamamatsu R2257P photomultiplier tube coupled to a photon-counting system, with wavelength selection provided by an iHR550 monochromator. Fluorescence decay curves were recorded using the same detection system connected to a digital oscilloscope.
The laser pulse energy was 50--70~$\mu$J at a repetition rate of 5~Hz, with pulse duration in the nanosecond range. The beam was not tightly focused, with a spot size of hundreds of $\mu$m.
      The laser linewidth is narrower than the inhomogeneous broadening of the Sm$^{3+}$ transitions being excited. We therefore expect that only a fraction of the Sm$^{3+}$ ions are excited by each pulse, and assume that most acceptor ions remain in their ground states.

\subsection{Theoretical background} \label{sec:theory}

\begin{figure}
      \centering
      \includegraphics[width=0.3\textwidth]{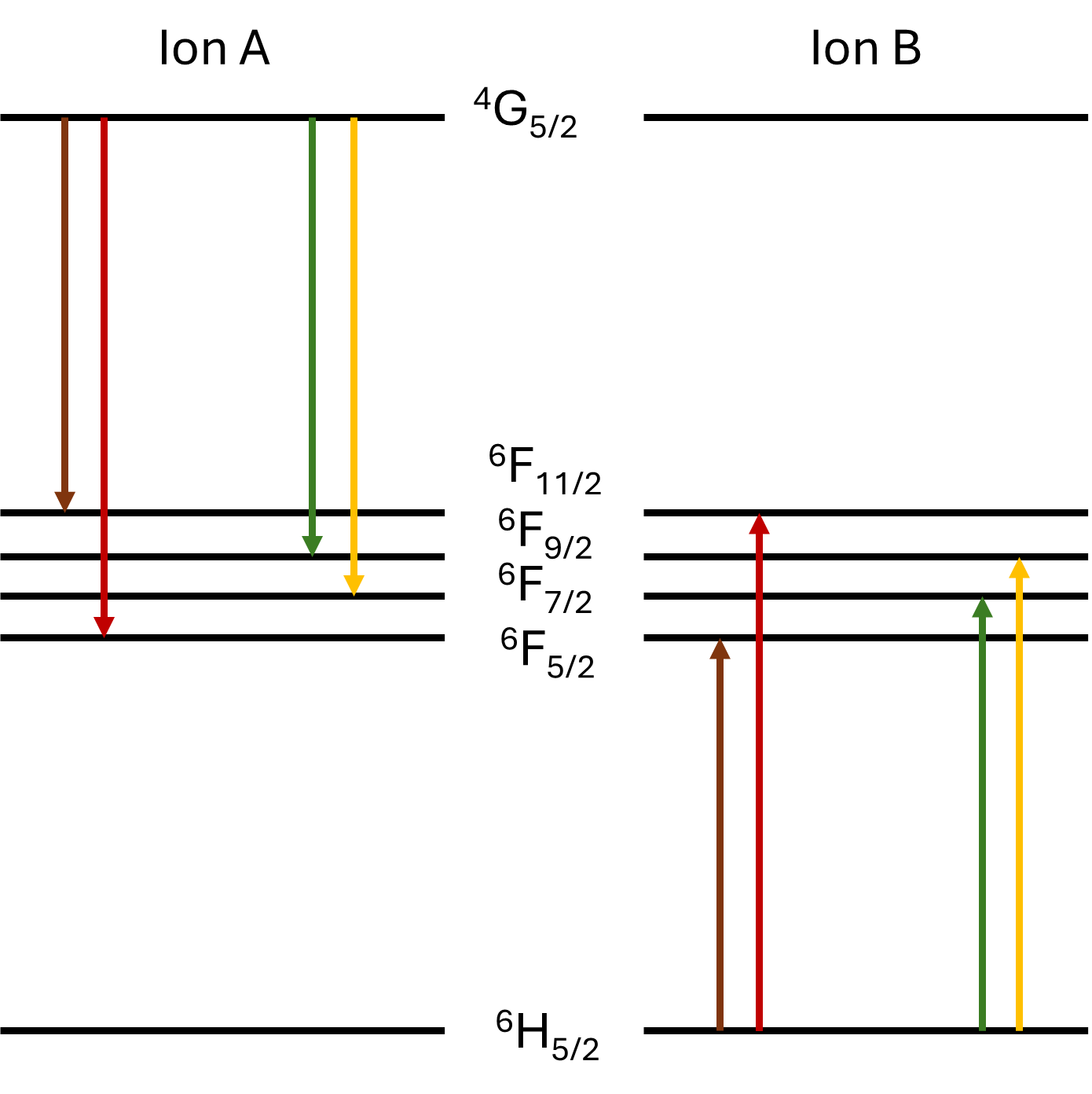}
      \caption{ \label{fig:pathway}
      Resonant or near-resonant cross-relaxation pathways between Sm$^{3+}$ ions:
      [$^4$G$_{5/2}{\rightarrow}^6$F$_{11/2}$]$\leftrightarrow$[$^6$H$_{5/2}{\rightarrow}^6$F$_{5/2}$],
      [$^4$G$_{5/2}{\rightarrow}^6$F$_{5/2}$]$\leftrightarrow$[$^6$H$_{5/2}{\rightarrow}^6$F$_{11/2}$],
      [$^4$G$_{5/2}{\rightarrow}^6$F$_{9/2}$]$\leftrightarrow$[$^6$H$_{5/2}{\rightarrow}^6$F$_{7/2}$],
      [$^4$G$_{5/2}{\rightarrow}^6$F$_{7/2}$]$\leftrightarrow$[$^6$H$_{5/2}{\rightarrow}^6$F$_{9/2}$].}
\end{figure}

In this section, we outline the theoretical framework used to analyse the energy-transfer dynamics observed in the fluorescence decay measurements. Our modelling is based on a statistical treatment of donor--acceptor configurations that considers the discrete nature of dopant distributions~\cite{van2010energy,vergeer2005quantum,martin2023dipole,Rabouw2014photonic,Mangnus2021}. This model makes a number of simplifying assumptions that are chosen to capture the dominant physics while maintaining computational tractability.
We assume that the configuration-independent baseline decay rate is
independent of dopant concentration and local configuration. Its
radiative contribution is expected to vary only weakly because the
parity-forbidden 4f--4f transitions are shielded by the outer electron
shells~\cite{henderson1989optical}. Other concentration-independent
non-radiative contributions, if present, are absorbed into the same
effective baseline rate.
Non-radiative relaxation within the donor ion is neglected, as it is expected to be minimal at low temperature in fluoride hosts because of their low phonon energies and the energy gap between $^4$G$_{5/2}$ and $^6$F$_{11/2}$ \cite{silva2005vibrational,tuyen2020k2yf5,gusowski2006crystal,sytsma1990decay,xiao2019investigation}.

In modelling the energy transfer, we focus on cross-relaxation processes between Sm$^{3+}$ ions and neglect resonant energy migration between excited ions, which was treated explicitly in Ref.~\cite{Yamaga2012resonant}.
While migration may occur in these systems, its inclusion would require a more detailed treatment of excitation transport that is beyond the scope of the present approach.
We also treat the cross-relaxation rates as isotropic, assuming that anisotropic effects average out and can be represented by an effective interaction strength. Approaches to relaxing these assumptions have been discussed in previous studies \cite{Luxbacher1995,Luxbacher1998, Luxbacher1999, Yamaga2012resonant} and could be explored in future work.
A full discrete migration treatment would require donor--donor transfer
coefficients, their distance and angular dependences, and propagation
through all possible dopant arrangements. These quantities are not
independently constrained by the present measurements. Introducing them
would substantially increase model complexity without ensuring that the
additional parameters could be reliably determined.

Non-radiative cross-relaxation pathways between Sm$^{3+}$ ions are governed by the energy level structure of the 4f$^5$ configuration. Closely spaced multiplets enable efficient energy transfer, with specific pathways governed by the energy mismatch between donor and acceptor transitions, as illustrated in Figure~\ref{fig:pathway}.

\subsubsection{Statistical configuration model of cross-relaxation}

We analysed the cross-relaxation process using a statistical model of donor--acceptor configurations based on previous studies \cite{van2010energy,vergeer2005quantum, Rabouw2014photonic, Mangnus2021, martin2023dipole}.
For each excited Sm$^{3+}$ ion, the fluorescence decay follows a single-exponential form:
\begin{equation}
      I_i(t) = e^{ -t(W_\mathrm{R} + W_{\mathrm{CR},i} )},
\end{equation}
where $W_\mathrm{R}$ is the configuration-independent baseline decay rate and $W_{\mathrm{CR},i}$ is the cross-relaxation decay rate.
The lifetime for ion $i$ is, therefore:
\begin{equation}
      \tau_i = \frac{1}{W_\mathrm{R} + W_{\mathrm{CR},i}} .
\end{equation}

The non-radiative cross-relaxation rate for a given Sm$^{3+}$ ion is the sum of contributions from all possible acceptor ions in the vicinity. We refer to a particular donor ion and its environment as a ``configuration'', for which the cross-relaxation rate can be expressed as:
\begin{equation}
      W_{\mathrm{CR},i} = C_\mathrm{CR}\sum_j  \left( \frac{r_0}{r_{j}} \right)^s ,
\end{equation}
where $r_0$ is the shortest possible Sm$^{3+}$--Sm$^{3+}$ separation on the Y$^{3+}$ sublattice, and the sum extends over all acceptor ions $j$ at distances $r_j$ from the donor ion.

The parameter $C_\mathrm{CR}$ represents the effective cross-relaxation rate for a single acceptor ion at $r_0$.
The exponent $s$ depends on the multipolar interaction type. In free space, this would be $s=6$ for dipole--dipole (DD), $s=8$ for dipole--quadrupole (DQ), and $s=10$ for quadrupole--quadrupole (QQ) interactions. In solids, however, dielectric screening and local-field effects modify these interactions, so the effective distance dependence may deviate from the ideal multipolar values \cite{hao2013sensing,van2010energy,forster1948,Luxbacher1995}. In particular, the DD interaction can be significantly screened, leading to an effective distance dependence that is steeper than $r^{-6}$, making it difficult to distinguish unambiguously between DD, DQ, and QQ interactions based solely on effective distance dependence.

In our previous work \cite{martin2023dipole}, we used a Monte Carlo approach to generate random donor--acceptor configurations and calculate an ensemble average over many possible donor--acceptor configurations:
\begin{equation} \label{eq:mc}
      I_{MC}(t) = \frac{1}{n}\sum_{i=1}^ne^{-(W_\mathrm{R}+W_{\mathrm{CR},i})t} ,
\end{equation}
where $n$ is the number of configurations. The ensemble decay is non-exponential, even though the decay of each individual configuration follows a single-exponential form.

The average over possible dopant arrangements can also be evaluated exactly \cite{Rabouw2014photonic}.
Each eligible acceptor site at distance $r_j$ from the donor has an
occupation $n_j$, equal to one if occupied and zero if empty. Site
occupations are assumed to be independent, with probability $c$ of occupation and
$1-c$ of being empty.
Then
\begin{equation}
      I_c(t)=e^{-W_R\,t}\left\langle\prod_j e^{-n_j\, C_{\mathrm{CR}}(r_0/r_j)^s \, t}\right\rangle
      =e^{-W_R\,t}\prod_j\left[(1-c)+c\,e^{-C_{\mathrm{CR}}(r_0/r_j)^s \,t}\right].
      \label{eq:product}
\end{equation}
For numerical stability, the product is evaluated through sums of logarithms, making use of functions that accurately compute $\exp(x)-1$ and $\log(1+x)$ for $x$ close to zero.
Replacing the sampled average over dopant arrangements with this exact
product formula removes Monte Carlo sampling error under the assumed
independent-site occupation model. It does not
remove uncertainty associated with site occupation, structural inputs, transfer-law parametrisation,
migration, or other model assumptions.
Structure data were obtained from the Materials Project, and the
pymatgen library was used to generate the Y-site environments and
donor--acceptor distances retained in the finite-lattice calculation. Sites were retained within 50~\AA\ of the donor.  A check against 50,000 Monte Carlo dopant arrangements per host gave agreement within sampling uncertainty.

Fluorescence decay curves measured at different concentrations for a given host were fitted simultaneously using a single set of model parameters ($C_\mathrm{CR}$ and $W_\mathrm{R}$). Since we cannot exclude other possible non-radiative channels, the fitted $W_\mathrm{R}$ may include contributions from both radiative and non-radiative decay processes.

\subsubsection{Inokuti--Hirayama continuum model}

The Inokuti--Hirayama (IH) continuum model assumes a random, spatially continuous distribution of acceptors, with number density $n_A=cN_Y$, where $c$ is the fractional occupation of Y sites and $N_Y$ is the Y-site number density.
The IH decay is \cite{Inokuti1965,Yamaga2012resonant}
\begin{equation}
      I_{\mathrm{IH},c}(t)
      =\exp[-W_Rt-\gamma_s(c)t^{3/s}],
      \qquad
      \gamma_s(c)
      =\frac{4\pi}{3}cN_Y\Gamma(1-3/s)\alpha_s^{3/s},
      \label{eq:ih}
\end{equation}
where $\Gamma$ is the gamma function and $s>3$.

We can relate the IH  parameter $\alpha_s$ to our $C_{\mathrm{CR}}$, $r$, and $r_0$ as follows:
\begin{equation}
      W_{\mathrm{CR}}(r)
      = C_{\mathrm{CR}}\left(\frac{r_0}{r}\right)^s
      = \frac{\alpha_s}{r^s},
      \qquad
      \alpha_s=C_{\mathrm{CR}}r_0^s.
\end{equation}

We also consider an IH model with an added hopping term,
\begin{equation}
      I_{\mathrm{IH+hop},c}(t)=I_{\mathrm{IH},c}(t)
      \exp\left[-H_{c_0}\left(\frac{c}{c_0}\right)^2t\right],
      \label{eq:ihhop}
\end{equation}
where $H_{c_0}\geq0$ is an independently fitted additional rate at reference concentration $c_0$. Its concentration-squared dependence follows a continuum hopping approximation \cite{Yamaga2012resonant}. At a single concentration, this additional exponential rate cannot be separated from $W_R$; it can only be determined from joint-concentration fits.

\subsubsection{Model-derived quantities}

Although $C_\mathrm{CR}$ is defined as the cross-relaxation rate at a fixed distance and might appear suitable for comparing hosts, we will see that its fitted value is highly sensitive to the assumed distance dependence, which limits its usefulness for direct comparison between different hosts.
To compare energy-transfer dynamics across hosts, it is useful to define additional model-derived quantities.
The ensemble mean lifetime $\tau_\mathrm{avg}$ is a useful quantity for comparing the overall decay behaviour, while the lifetime-derived effective cross-relaxation rate $W_\mathrm{CR,eff}$ and efficiency $\eta_\mathrm{CR}$ describe cross-relaxation relative to the model's baseline decay.

We define an ensemble mean lifetime as either the average of the lifetimes for each configuration:
\begin{equation}
      \tau_\mathrm{avg} =
      \frac{1}{n}\sum_{i=1}^n \tau_i
      = \frac{1}{n}\sum_{i=1}^n \frac{1}{W_\mathrm{R} + W_{\mathrm{CR},i}}.
      \label{eq:tau_avg}
\end{equation}
or the exact ensemble average of the lifetimes:
\begin{equation}
      \tau_{\mathrm{avg}}
      =\langle (W_R+W_{\mathrm{CR},i})^{-1}\rangle
      =\int_0^\infty I_c(t)\,dt .
\end{equation}

From this average lifetime, we define an effective total decay rate $W_\mathrm{total,avg} = 1/\tau_\mathrm{avg}$. It is important to note that the alternative approach of averaging the total rate, $\langle W_\mathrm{total} \rangle = \langle W_\mathrm{R} + W_{\mathrm{CR},i} \rangle$, gives a markedly different result because of the non-linear relationship between rates and lifetimes.
We then define a lifetime-derived effective cross-relaxation rate
\begin{equation}
      W_\mathrm{CR,eff}
      = W_\mathrm{total,avg}  - W_\mathrm{R}
      = \frac{1}{\tau_\mathrm{avg}} - W_\mathrm{R}.
      \label{eq:eq_rate}
\end{equation}

The cross-relaxation efficiency is defined as the ensemble-averaged fraction of the total decay arising from cross-relaxation:
\begin{equation}
      \eta_{\mathrm{CR}}=\left\langle \frac{W_{\mathrm{CR},i}}{W_R+W_{\mathrm{CR},i}}\right\rangle
      =1-W_R\tau_{\mathrm{avg}}.
      \label{eq:eq_efficiency}
\end{equation}
If $W_R$ is purely radiative and other non-radiative processes are absent, the quantum yield is $1 - \eta_\mathrm{CR}$.

We also define a near-site cross-relaxation efficiency, $\eta_\mathrm{CR,near}$, as the ensemble-averaged fraction of the total decay arising from acceptors within 4.5~\AA\ of the donor:
\begin{equation}
      \eta_{\mathrm{CR,near}} = \left\langle \frac{W_{\mathrm{CR,near},i}} {W_\mathrm{R}+W_{\mathrm{CR},i}} \right\rangle , \label{eq:eq_efficiency_near} \end{equation}
where $W_{\mathrm{CR,near},i}$ is the contribution to the cross-relaxation rate from occupied acceptor sites with $r_j<4.5$~\AA. The ratio $\eta_\mathrm{CR,near}/\eta_\mathrm{CR}$ therefore gives the fraction of cross-relaxation attributable to acceptors within 4.5~\AA.
\clearpage

\begin{figure}
      \centering
      \includegraphics[width=1.0\textwidth]{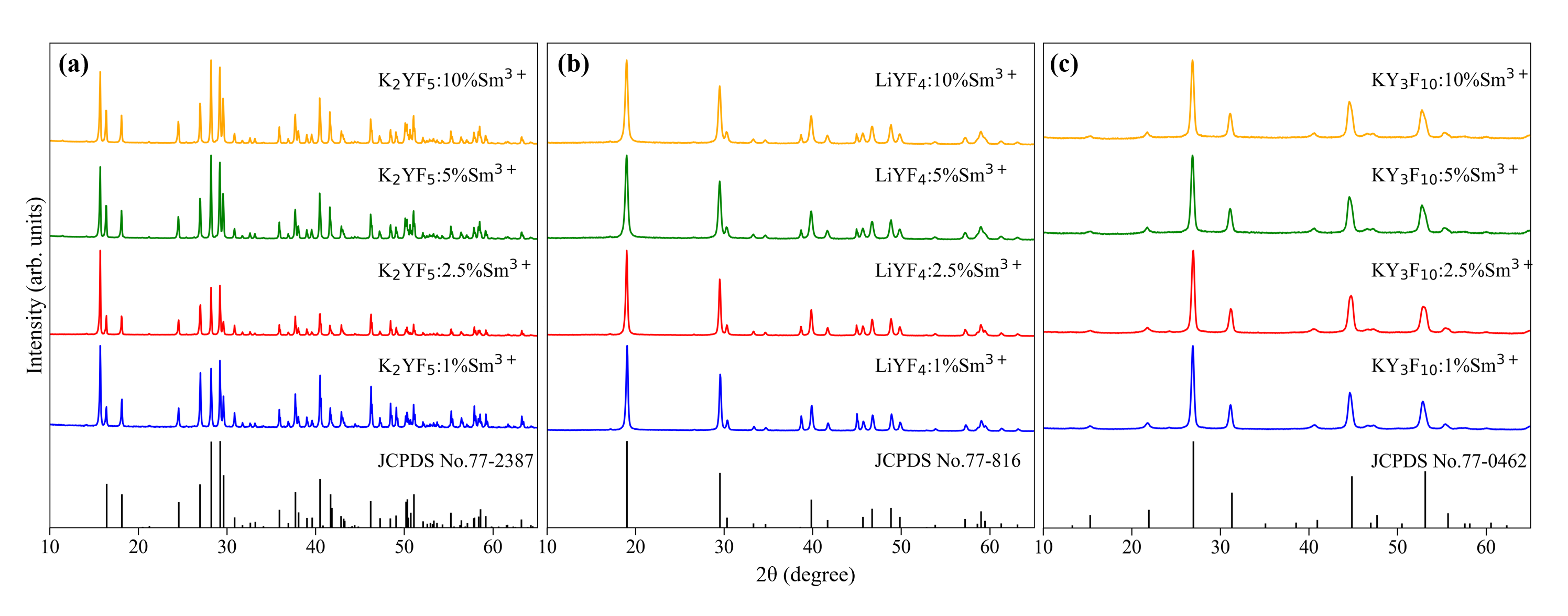}
      \caption{ \label{fig:XRD}
            XRD patterns of  (a) K$_2$YF$_5$, (b) LiYF$_4$, and (c) KY$_3$F$_{10}$ samples doped with 1--10~mol\% Sm$^{3+}$ measured at room temperature using Cu~K$\alpha$ radiation.
      }
\end{figure}

\begin{figure}
      \centering
      \includegraphics[width=1.0\textwidth]{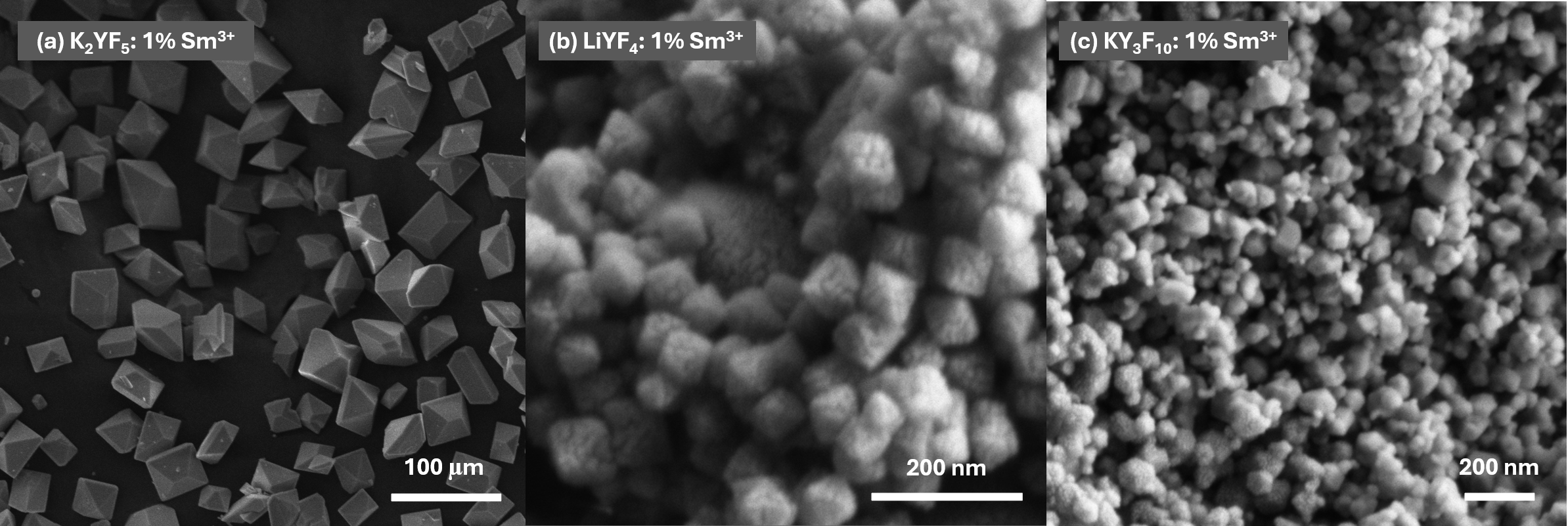}
      \caption{ \label{fig:SEM}
            SEM images of (a) K$_2$YF$_5$, (b) LiYF$_4$, and (c) KY$_3$F$_{10}$ doped with 1\% Sm$^{3+}$ measured at room temperature.
      }
\end{figure}

\begin{figure}
      \centering
      \includegraphics[width=1.0\textwidth]{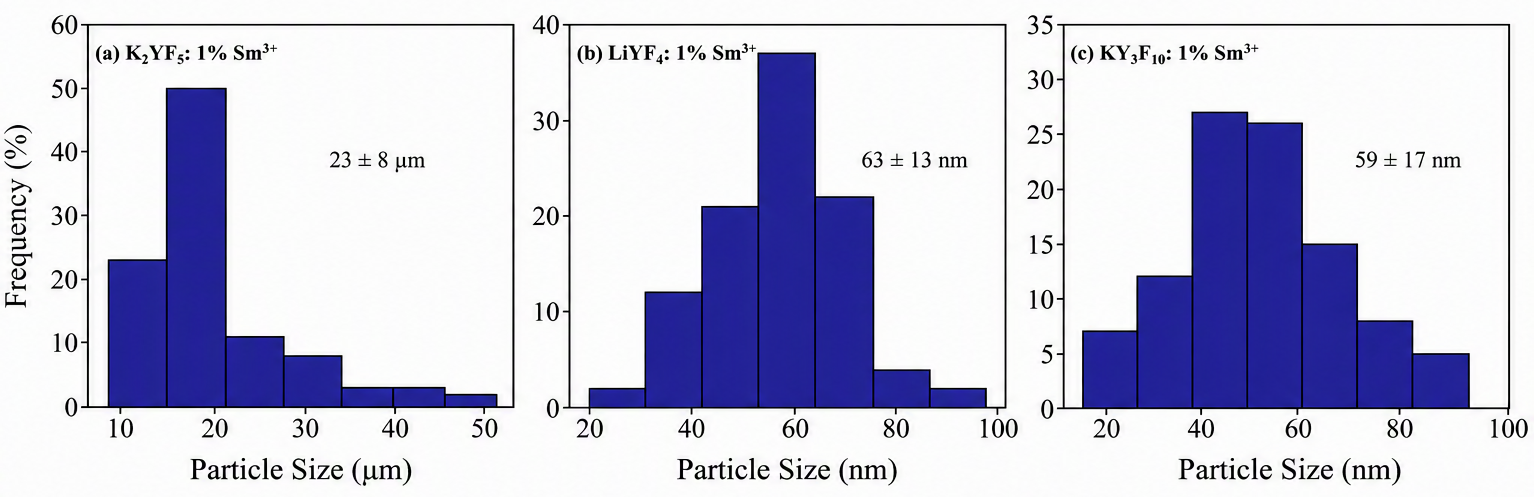}
      \caption{ \label{fig:Size_distribution}
            Particle size distribution of (a) K$_2$YF$_5$, (b) LiYF$_4$, and (c) KY$_3$F$_{10}$ doped with 1\% Sm$^{3+}$ measured at room temperature.
      }
\end{figure}

\clearpage

\begin{table}[tb!]
      \caption{ \label{tab:structure}
            Structure information and donor--acceptor distances ($r_\mathrm{DA}$) for K$_2$YF$_5$, LiYF$_4$, and KY$_3$F$_{10}$. Distances are given in \AA, and the number of acceptor sites at each distance is given in parentheses.
            Distances are calculated between Y$^{3+}$ sites, assuming substitutional doping by Sm$^{3+}$.
      }
      \footnotesize
      \renewcommand{\arraystretch}{1.3}
      \begin{tabular}{l@{\hskip 10mm}l@{\hskip 10mm}l@{\hskip 10mm}l}            \hline
                                                       & K$_2$YF$_5$       & LiYF$_4$                   & KY$_3$F$_{10}$                 \\
            \hline
            Reference                                  & \cite{Loncke2007} & \cite{goryunov1992crystal} & \cite{grzechnik2002refinement} \\
            Crystal structure                          & Orthorhombic      & Tetragonal                 & Cubic                          \\
            Space group                                & Pnam              & I4$_1$/a                   & Fm$\bar{3}$m                   \\
            Site symmetry                              & C$_s$             & S$_4$                      & C$_{4v}$                       \\
            $r_0$  (\AA)                               & 3.72              & 3.72                       & 3.91                           \\
            Number of Y$^{3+}$ sites within $4.5$\,\AA & 2                 & 4                          & 8                              \\
            $r_\mathrm{DA} < 4.5$                      & 3.72  (2)         & 3.72 (4)                   & 3.91 (4), 4.24 (4)             \\
            $4.5 \leq r_\mathrm{DA}<6.0$               & 5.87 (2)          & 5.14 (4)                   & 5.54 (1), 5.77 (4), 5.99 (1)   \\
            \hline
      \end{tabular}
\end{table}

\section{Results and discussion}
\subsection{Phase, morphology, and composition}

The XRD patterns of K$_2$YF$_5$, LiYF$_4$, and KY$_3$F$_{10}$ are shown in Figure~\ref{fig:XRD}. All diffraction profiles match well with the corresponding reference patterns, confirming the successful formation of the intended phases. The only exception is LiYF$_4$, which exhibits an additional peak attributable to a minor LiF impurity \cite{zhang2010hydrothermal}. This secondary phase is unlikely to significantly alter the local crystal-field environment of most Sm$^{3+}$ ions and is therefore not expected to materially affect the spectroscopic conclusions. The sample morphologies obtained from SEM are presented in Figure~\ref{fig:SEM} and particle-size distributions are shown in Figure~\ref{fig:Size_distribution}.

The differences in particle size and morphology are confounded with the differences in host composition: K$_2$YF$_5$ forms microparticles, whereas LiYF$_4$ and KY$_3$F$_{10}$ form nanoparticles. Surface defects, adsorbates, or other surface-related non-radiative processes may therefore contribute differently to the measured decay dynamics, particularly for the nanoparticle samples. The present measurements do not independently separate these effects from those of bulk crystal structure and donor--acceptor geometry. Consequently, the following comparisons should be understood as comparisons among the present materials rather than as controlled tests of crystal structure alone.

The structural parameters relevant to energy-transfer dynamics are summarised in Table~\ref{tab:structure}. The near-site range is defined by $r_j<4.5$~\AA. K$_2$YF$_5$ and LiYF$_4$ have two and four near sites, respectively; KY$_3$F$_{10}$ has eight, including four at 3.91~\AA\ and four at 4.24~\AA. These differences in the number and distribution of near sites are expected to produce distinct cross-relaxation dynamics.

The calculations use the ideal host structures and do not include concentration-dependent lattice relaxation. As a sensitivity estimate, a 1\% increase in donor--acceptor distance reduces an individual pair rate by approximately 6\%, 8\%, and 10\% for $s=6$, 8, and 10, respectively.
Such structural changes could materially affect fitted numerical
parameters, but are unlikely by themselves to account for the
host-to-host differences reported below. This pair-rate sensitivity
estimate does not determine the actual concentration-dependent
structural change and does not replace concentration-dependent
structural refinement.

\clearpage
\begin{figure}
      \centering
      \includegraphics[width=0.6\textwidth]{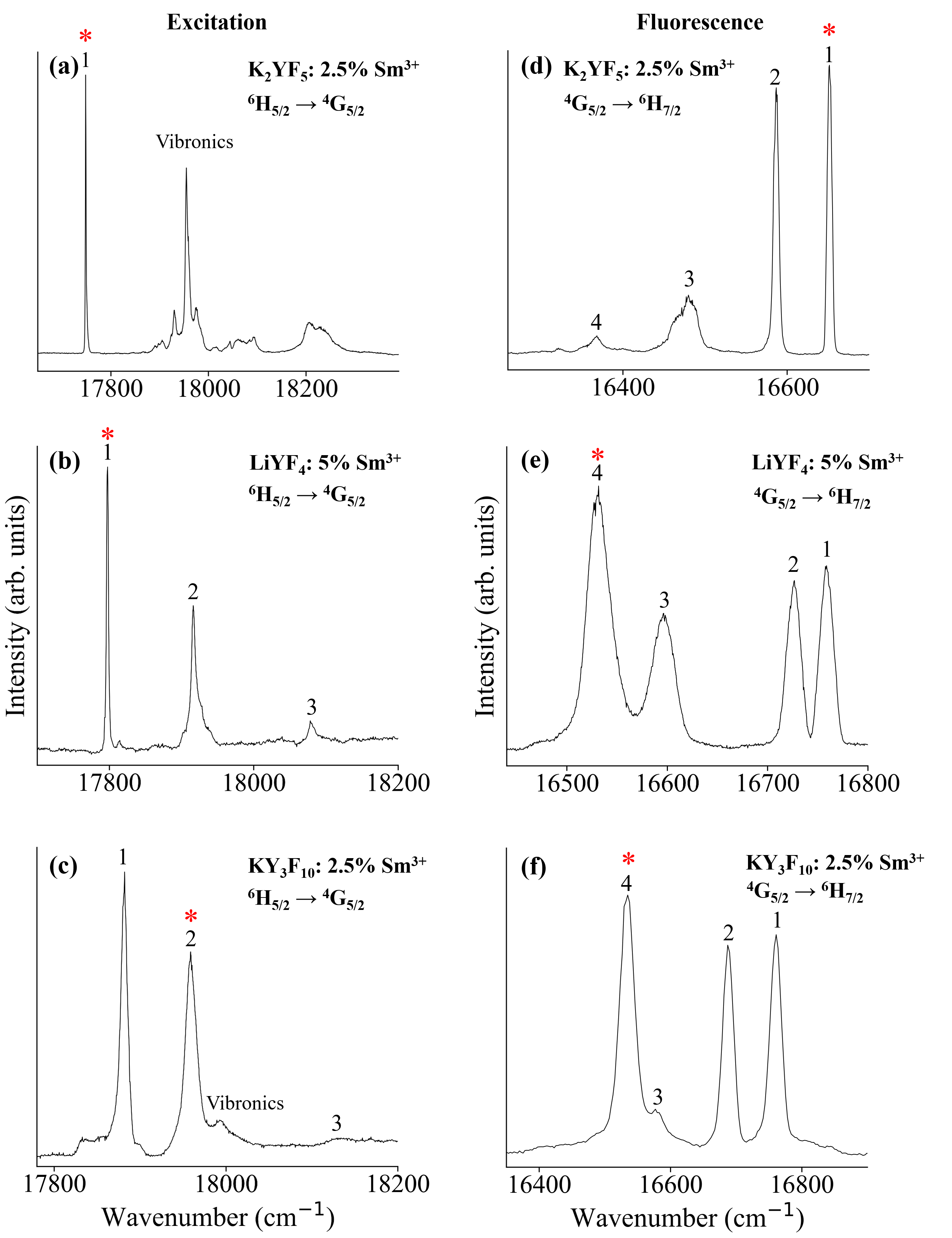}
      \caption{ \label{fig:Excitation}
            Excitation and fluorescence spectra of doped fluoride hosts measured at 10~K.
            (a--c) Excitation spectra of 2.5\%-doped K$_2$YF$_5$, LiYF$_4$, and KY$_3$F$_{10}$ samples, respectively.
            (d--f) Fluorescence spectra of 2.5\%-doped K$_2$YF$_5$, 5\%-doped LiYF$_4$, and 2.5\%-doped KY$_3$F$_{10}$ samples, respectively.
            Asterisks in (a--c) indicate the excitation energies used for spectral and decay measurements, while those in (d--f) indicate the monitoring energies for excitation and fluorescence decay.
      }
\end{figure}

\subsection{Time-resolved fluorescence transient measurements and energy-transfer analysis}

\subsubsection{Excitation and fluorescence spectra}

Figure~\ref{fig:Excitation} shows the excitation and fluorescence spectra of K$_2$YF$_5$, LiYF$_4$, and KY$_3$F$_{10}$. Figures~\ref{fig:Excitation}(a--c) show excitation spectra for the $^6$H$_{5/2}\rightarrow^4$G$_{5/2}$ transition, monitored at the $^4$G$_{5/2}\rightarrow^6$H$_{7/2}$ emission. Figures~\ref{fig:Excitation}(d--f) show the corresponding fluorescence spectra under direct excitation to the $^4$G$_{5/2}$ level. Direct excitation of the $^4G_{5/2}$ level avoids rise-time
contributions from relaxation through higher-lying levels. The spectra are consistent with previous reports~\cite{chanprakhon2025,Yamaga2012resonant,martin2023dipole}.

\clearpage
\begin{figure}
      \centering
      \begin{minipage}{0.40\textwidth}
            \centering\textbf{(a) K$_2$YF$_5$:Sm$^{3+}$}, $s=9.5$\par
            \includegraphics[width=\linewidth]{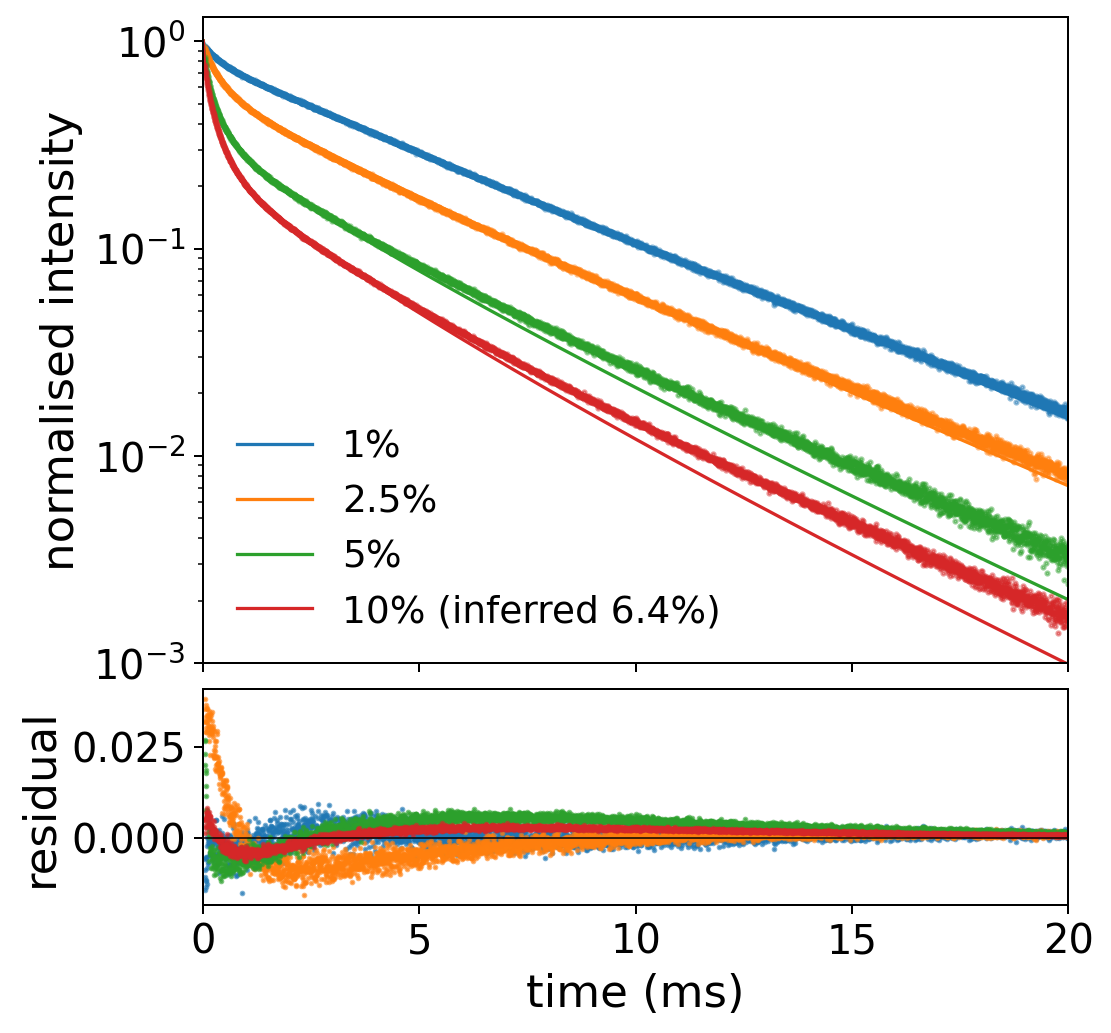}
      \end{minipage}\par
      \begin{minipage}{0.40\textwidth}
            \centering\textbf{(b) LiYF$_4$:Sm$^{3+}$}, $s=6.5$\par
            \includegraphics[width=\linewidth]{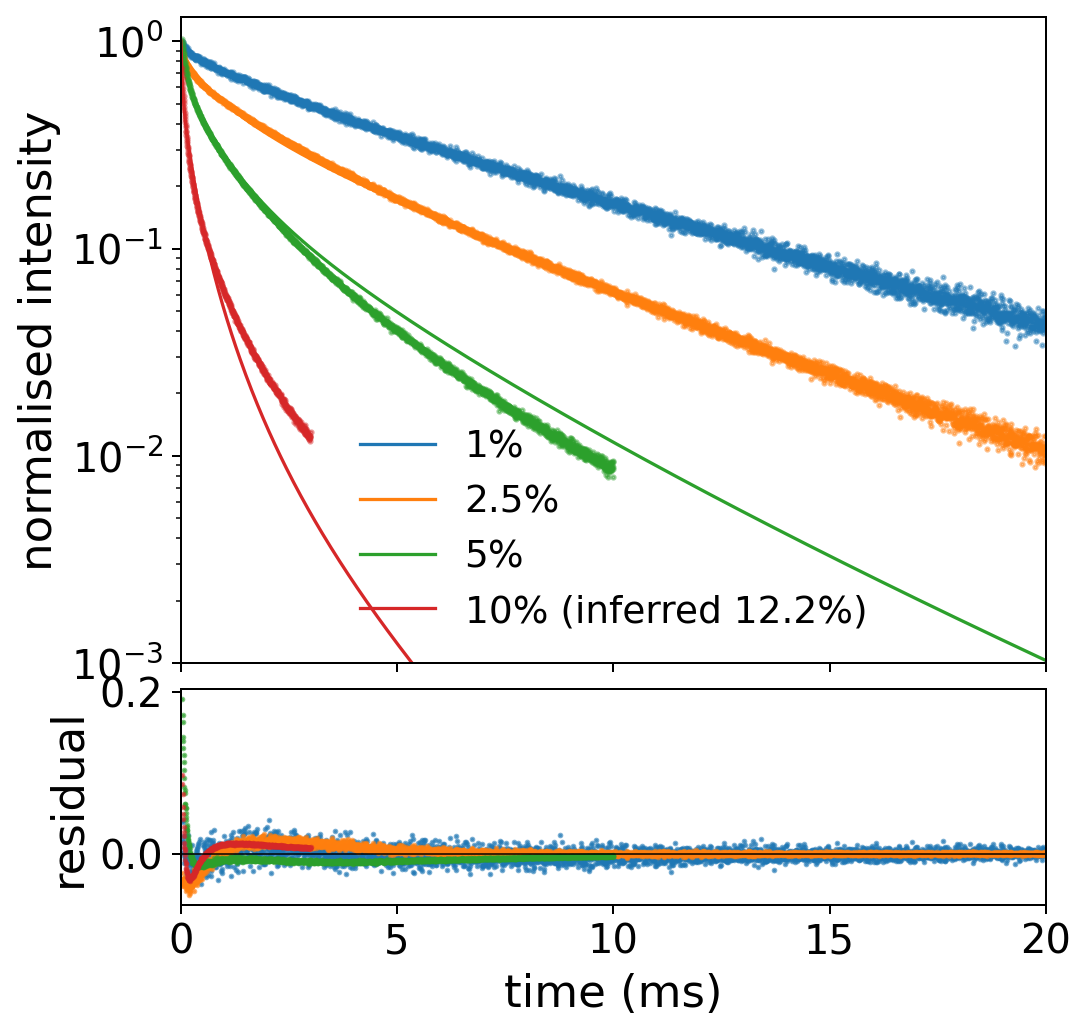}
      \end{minipage}\par
      \begin{minipage}{0.40\textwidth}
            \centering\textbf{(c) KY$_3$F$_{10}$:Sm$^{3+}$}, $s=8.0$\par
            \includegraphics[width=\linewidth]{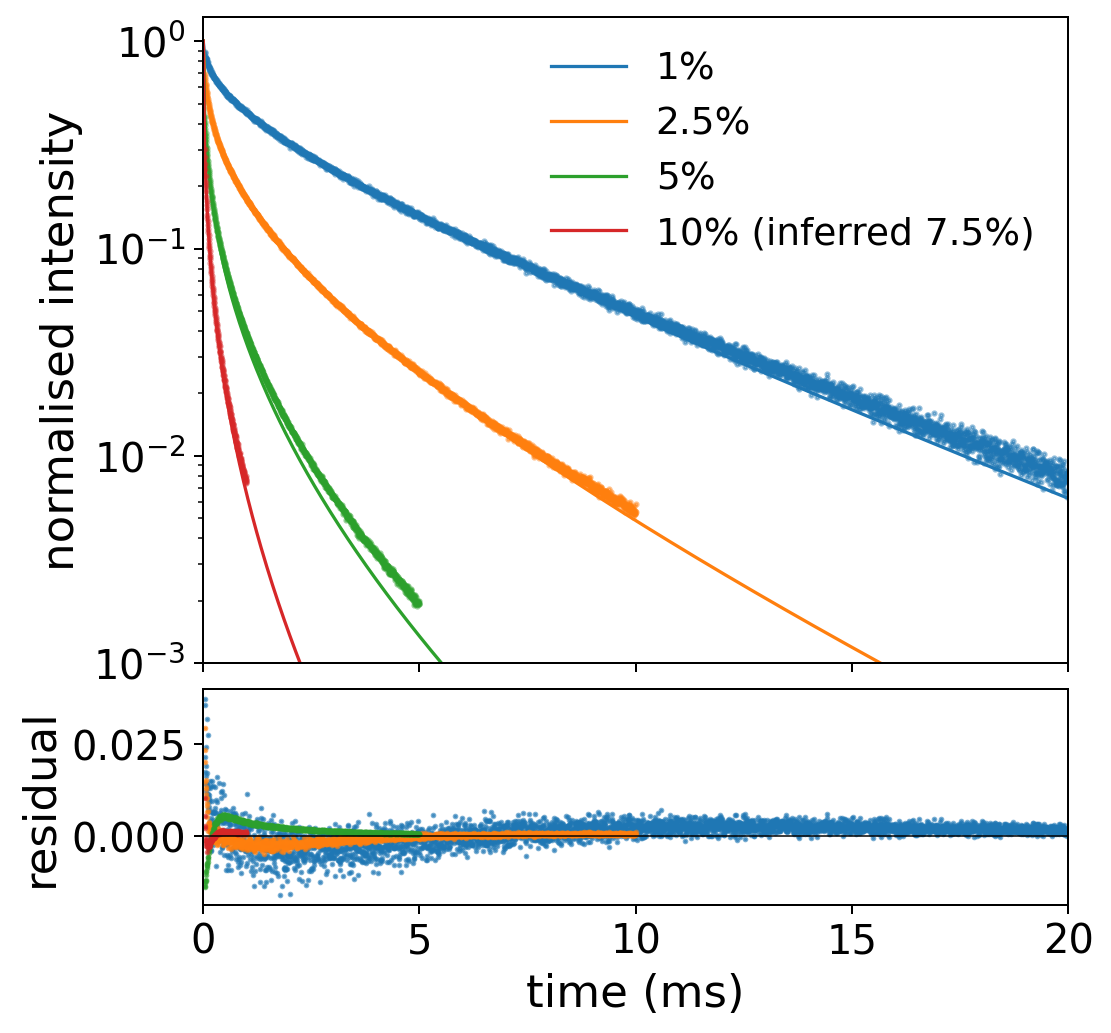}
      \end{minipage}
      \caption{Measured decays and configuration-model curves at the selected exponents for (a) K$_2$YF$_5$, (b) LiYF$_4$, and (c) KY$_3$F$_{10}$ using the 30~$\mu$s fit-start parameters in Table~\ref{tab:fits}. Residuals are shown below each decay. The 1--5\% traces determine the shared parameters; the nominal 10\% curve uses a separately inferred effective concentration.}\label{fig:fits}\label{fig:ET_fitting}
\end{figure}

\clearpage

\begin{figure}
      \centering
      \begin{minipage}[t]{0.32\textwidth}
            \centering\small\textbf{(a) K$_2$YF$_5$:Sm$^{3+}$}\par
            \includegraphics[width=\linewidth]{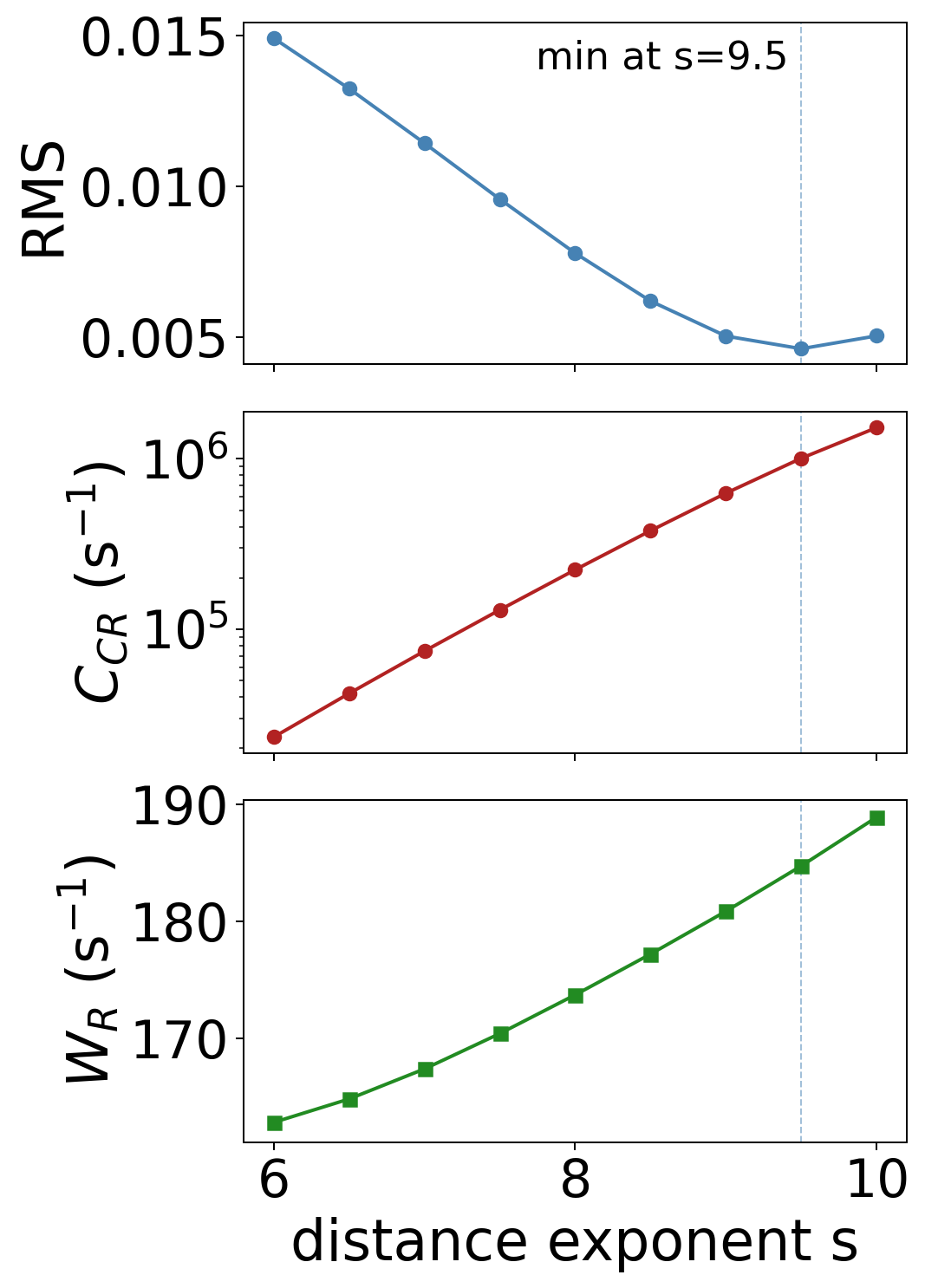}
      \end{minipage}\hfill
      \begin{minipage}[t]{0.32\textwidth}
            \centering\small\textbf{(b) LiYF$_4$:Sm$^{3+}$}\par
            \includegraphics[width=\linewidth]{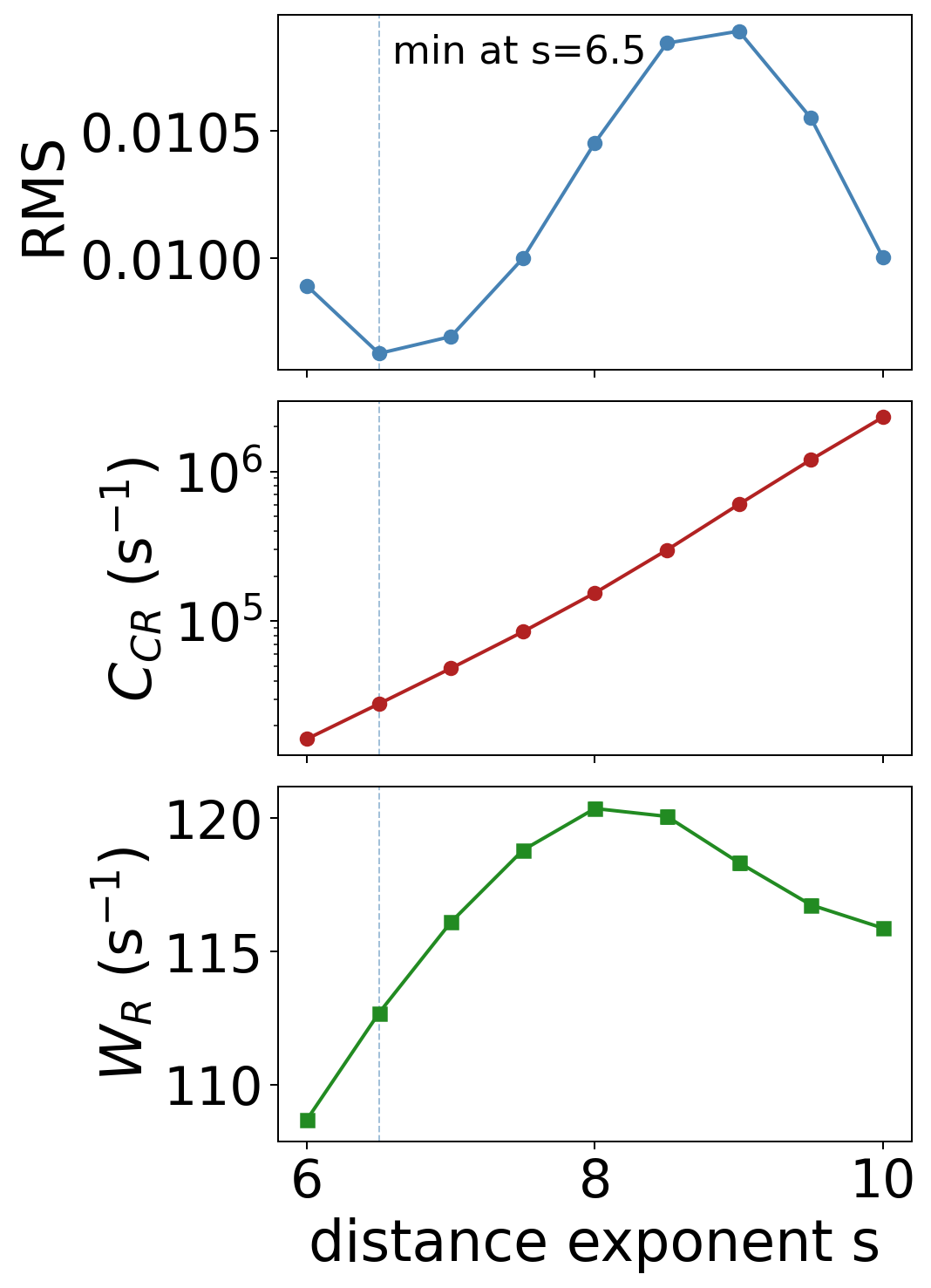}
      \end{minipage}\hfill
      \begin{minipage}[t]{0.32\textwidth}
            \centering\small\textbf{(c) KY$_3$F$_{10}$:Sm$^{3+}$}\par
            \includegraphics[width=\linewidth]{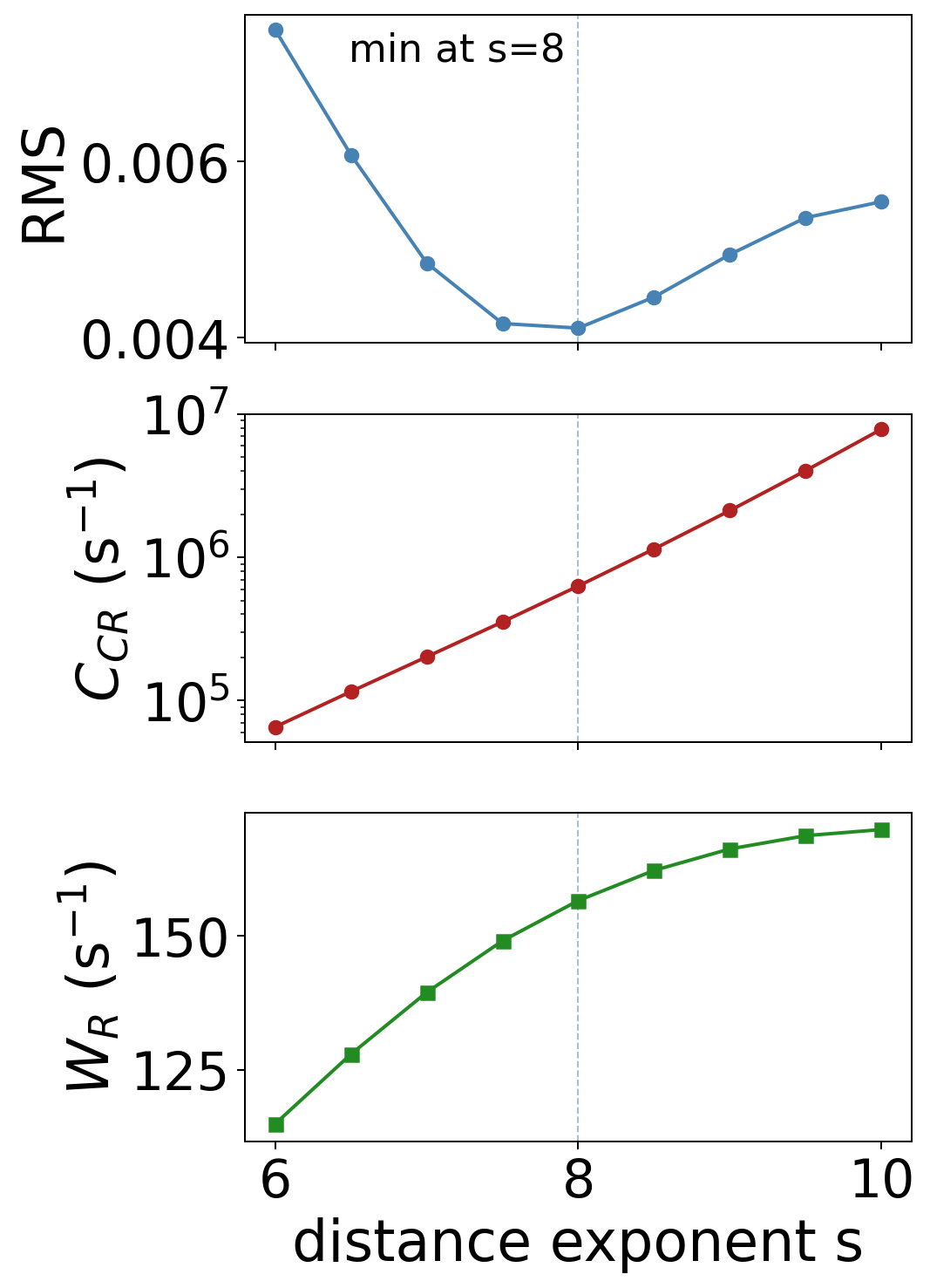}
      \end{minipage}
      \caption{RMS residual and fitted parameters as functions of $s$ for (a) K$_2$YF$_5$, (b) LiYF$_4$, and (c) KY$_3$F$_{10}$, using a 30~$\mu$s fit start. The scans cover $s=6$--10 in steps of 0.5; vertical axis ranges differ between hosts.}\label{fig:scan}
\end{figure}

\begin{table}
      \caption{Selected configuration-model fits to the 1--5~mol\% traces for three fit-start times. At each fit start, the selected exponent minimises RMS over $s=6$--10 in steps of 0.5. RMS values are not directly comparable between fit starts because different data points are included.
            Other results use parameters obtained with a 30~$\mu$s fit start.}\label{tab:fits}
      \centering\small
      \begin{tabular}{lrrrrr}
            \hline
            Host           & Fit start ($\mu$s) & $s$  & $C_{\mathrm{CR}}$ (s$^{-1}$) & $W_R$ (s$^{-1}$) & RMS      \\
            \hline
            K$_2$YF$_5$    & 30                 & 9.5  & $1.009\times10^6$            & 184.7            & 0.004616 \\
                           & 100                & 9.5  & $8.516\times10^5$            & 185.9            & 0.004263 \\
                           & 300                & 10.0 & $9.211\times10^5$            & 190.0            & 0.003461 \\[3pt]
            LiYF$_4$       & 30                 & 6.5  & $2.806\times10^4$            & 112.7            & 0.009627 \\
                           & 100                & 10.0 & $2.541\times10^6$            & 114.2            & 0.007682 \\
                           & 300                & 9.5  & $1.467\times10^6$            & 113.5            & 0.006404 \\[3pt]
            KY$_3$F$_{10}$ & 30                 & 8.0  & $6.304\times10^5$            & 156.6            & 0.004104 \\
                           & 100                & 10.0 & $9.095\times10^6$            & 162.9            & 0.003255 \\
                           & 300                & 10.0 & $9.776\times10^6$            & 159.4            & 0.002531 \\
            \hline
      \end{tabular}
\end{table}

\clearpage

\subsubsection{Fluorescence decay}

Figure~\ref{fig:ET_fitting} shows the fluorescence decay curves and corresponding fits for the three host materials.
All samples show pronounced non-exponential decay, consistent with a
distribution of donor--acceptor environments and associated transfer
rates. At long times, the decay becomes approximately single exponential and is increasingly dominated by the configuration-independent baseline rate $W_\mathrm{R}$. Cross-relaxation becomes increasingly significant at higher concentrations. At a given concentration, decay is fastest in KY$_3$F$_{10}$, followed by LiYF$_4$, while K$_2$YF$_5$ shows the slowest decay, indicating weaker cross-relaxation.

\subsubsection{Analysis with the configuration model}

For each host, the 1\%, 2.5\%, and 5\% Sm$^{3+}$ traces were fitted simultaneously. The baseline fits used a 30~$\mu$s fit start, excluding earlier data affected by laser scatter. The data were averaged over 5~$\mu$s intervals to reduce noise and the number of fitted points. For the 1\%, 2.5\%, and 5\% traces, respectively, the fit end times were 20, 20, and 20~ms for K$_2$YF$_5$; 20, 20, and 10~ms for LiYF$_4$; and 20, 10, and 5~ms for KY$_3$F$_{10}$. We scanned $s=6$--10 in steps of 0.5 and selected the minimum-RMS fit for each host (Fig.~\ref{fig:scan} and Table~\ref{tab:fits}). Using those baseline parameters, we separately inferred effective concentrations of 6.40\%, 12.22\%, and 7.54\% for the nominal 10~mol\% traces of K$_2$YF$_5$, LiYF$_4$, and KY$_3$F$_{10}$, respectively. Their fit end times were 20, 3, and 1~ms, respectively. Figure~\ref{fig:ET_fitting} compares the baseline fits with the measured traces.

For the 30~$\mu$s fits at their minimum-RMS exponents, the approximate parameter uncertainties, conditional on the selected exponent and fit window, are as follows for K$_2$YF$_5$, LiYF$_4$, and KY$_3$F$_{10}$, respectively: standard errors in $C_{\mathrm{CR}}$ are $5.93\times10^3$, 120, and $1.62\times10^3$~s$^{-1}$, and those in $W_R$ are 0.103, 0.195, and 0.221~s$^{-1}$. The corresponding parameter correlations are $-0.63$, $-0.73$, and $-0.73$. These estimates do not include uncertainty from fit-window choice, correlated residuals, structural inputs, or other model assumptions.

To check the sensitivity of the fits to the data window, fits with 100 and 300~$\mu$s fit starts were carried out. These fits retained the original end times. These later fit starts change the selected exponents, particularly for LiYF$_4$ and KY$_3$F$_{10}$ (Table~\ref{tab:fits}); several minima occur at the highest exponent tested. RMS values across fit starts are not directly comparable because different sets of data points are included.

The inferred concentrations of the nominal 10~mol\% samples are
model-derived effective concentrations, not independent measurements
of composition. Their deviations from the nominal concentrations may
reflect compositional differences, non-random dopant distributions,
sample heterogeneity, unmodelled decay processes, or limitations of
the assumed transfer model.
The configuration model assumes independent random occupation of Y sites;
clustering or a tendency for Sm$^{3+}$ ions to avoid nearby sites would change the
probabilities of arrangements with nearby acceptors and could alter the
fitted parameters.

The configuration model reproduces the principal concentration-dependent features of the fluorescence decay curves for all three hosts. For each host, a single set of parameters was fitted simultaneously to the 1, 2.5, and 5~mol\% decay curves, so the parameters must account for both the decay shapes and their concentration dependence.

Although $W_\mathrm{R}$ is treated as concentration- and configuration-independent within each host, its fitted value varies with the assumed distance dependence because $W_\mathrm{R}$ and $C_\mathrm{CR}$ are partially correlated fit parameters. Accordingly, the fitted $W_\mathrm{R}$ values should be interpreted as effective model parameters rather than direct measurements of intrinsic radiative rates.
For the 30~$\mu$s fit start, the RMS profile varies most strongly with $s$ for K$_2$YF$_5$ and is comparatively shallow for LiYF$_4$. However, the selected LiYF$_4$ exponent is nevertheless highly sensitive to the fit-start time.
The model reproduces the principal concentration-dependent trends, with residual structure most evident for LiYF$_4$ at early times.

These fitted parameters provide a basis for comparison with previous studies.
For the 30~$\mu$s fit start, the minimum-RMS configuration-model fit for KY$_3$F$_{10}$ occurs at $s=8$, consistent with the effective $r^{-8}$ dependence reported previously for nanocrystalline samples \cite{martin2023dipole}. However, later fit starts shift the selected exponent to the highest exponent tested, so this agreement does not establish a unique microscopic assignment.
Bulk crystal studies for K$_2$YF$_5$~\cite{khaidukov2021study} and LiYF$_4$~\cite{Yamaga2012resonant} inferred a dipole--quadrupole ($r^{-8}$) and
dipole--dipole ($r^{-6}$) dependence, respectively, both of which differ from the present results. However, the analysis in these studies was based on a continuum model, which does not capture the discrete nature of dopant distributions.

The cross-relaxation coefficient $C_\mathrm{CR}$ is highly sensitive to the assumed distance dependence, increasing by approximately one order of magnitude whenever the exponent $s$ increases by 2.
This reflects the rapid decay of configurations containing occupied near sites, particularly at larger fitted exponents, whose fastest components are not well resolved in the present measurements. As a result, the fitted $C_\mathrm{CR}$ is constrained primarily by the resolved decay of configurations without occupied near sites.
As $s$ increases, contributions from distant acceptors are further suppressed, requiring larger $C_\mathrm{CR}$ values to reproduce the measured decay.

\newpage

\begin{figure}
      \centering\includegraphics[width=0.48\textwidth]{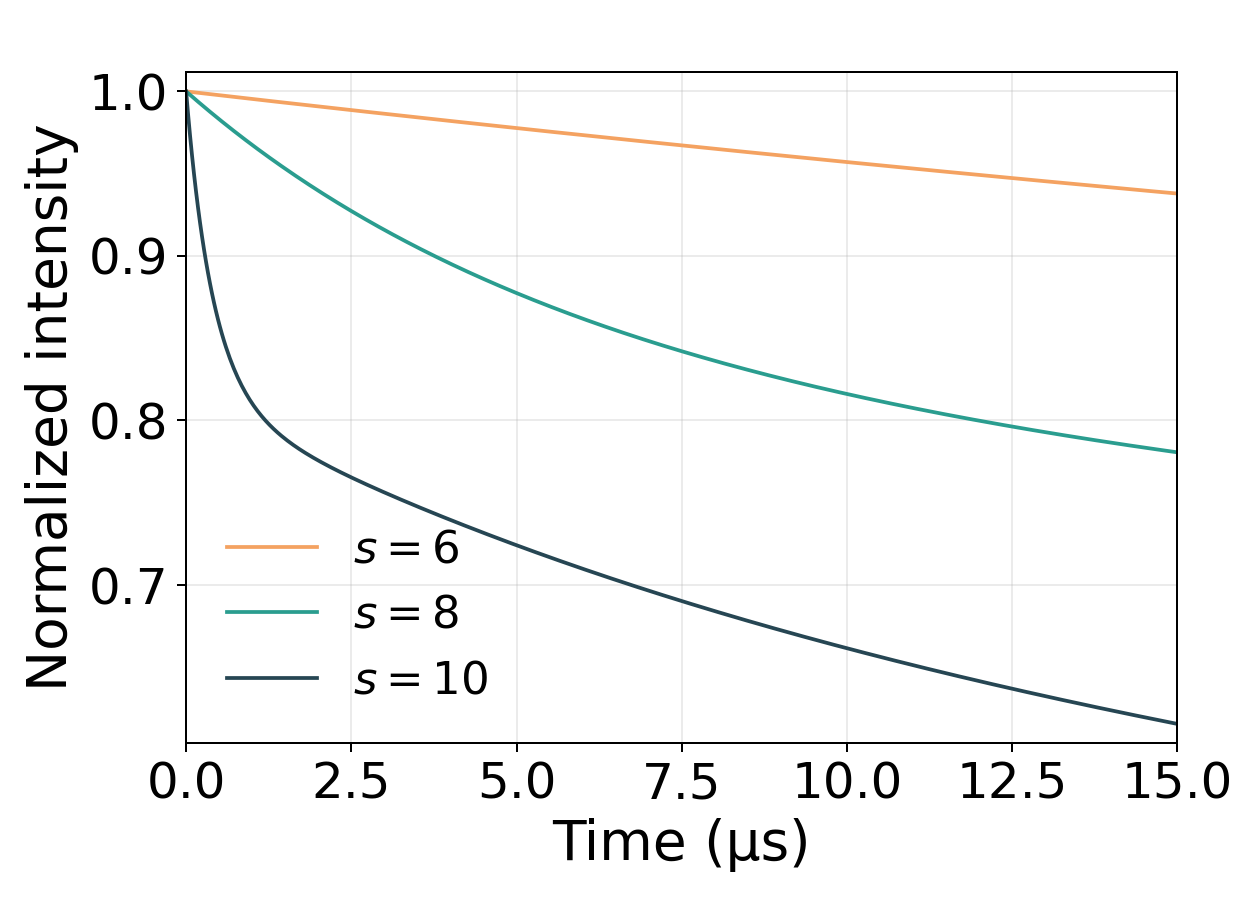}
      \caption{Calculated 0--15~$\mu$s decay curves for 5\% Sm$^{3+}$ in LiYF$_4$, using the exact-product joint-fit parameters for $s=6$, 8, and 10, respectively: $C_{\mathrm{CR}}=1.634\times10^4$, $1.543\times10^5$, and $2.300\times10^6$~s$^{-1}$ and $W_R=108.7$, 120.4, and 115.9~s$^{-1}$. Each curve is normalised to unity at $t=0$. The entire interval precedes the 30~$\mu$s fit start and is therefore a model extrapolation, not measured data. The selected minimum within $6\leq s\leq10$ is at $s=6.5$, not one of the three integer exponents shown.}\label{fig:short_exponents}\label{fig:different_interaction}
\end{figure}

\subsubsection{Short-time behaviour and near-site contributions}

To assess the contribution of fast-decaying configurations that are not captured in the experimental time window, we consider the modelled behaviour at short times.
Figure~\ref{fig:different_interaction} shows calculated short-time decay curves (0--15~$\mu$s) for LiYF$_4$ at 5\% Sm$^{3+}$. The curves use separate joint-fit parameters for $s=6$, 8, and 10, listed in the figure caption.

For a single occupied near site at the shortest donor--acceptor distance,
the pair-transfer times
$1/C_\mathrm{CR}$ are approximately 61, 6.5, and 0.43~$\mu$s for
the $s=6$, 8, and 10 fits, respectively. These are single-pair
transfer times, not complete configuration lifetimes, which also depend
on $W_\mathrm{R}$ and all other occupied sites. The pair-transfer
times for the $s=8$ and $s=10$ fits are shorter than the
30~$\mu$s fit start, whereas that for $s=6$ is longer.
Near-site occupation can therefore contribute to rapid unresolved
early-time decay, particularly for the larger exponents.

Measurements with reliable $\mu$s time resolution would provide better discrimination between values of $s$. In the present measurements, the earliest part of the decay is obscured by scattered laser light, and the experiment was designed to record decay over timescales extending to tens of milliseconds. The fastest decay components are therefore not resolved sufficiently well to constrain $s$.
To our knowledge, this limitation has not been explicitly discussed in previous analyses of Sm$^{3+}$ cross-relaxation~\cite{martin2023dipole,Yamaga2012resonant,khaidukov2021study}.
Indeed, the measurements of Yamaga \textit{et al.}~\cite{Yamaga2012resonant} involved excitation into higher-lying states, which further limits the temporal resolution for capturing the fastest decay components, since the initial population of the relevant lower-lying states is delayed and broadened by the relaxation from the excited states.

\clearpage
\subsubsection{Geometry and cross-relaxation coefficients}

\begin{table}
      \caption{Relative common-reference distance-weighted acceptor-site sums and independently
            fitted $s=6$ cross-relaxation coefficients. Each quantity is normalised
            to its K$_2$YF$_5$ value.}
      \label{tab:geometry}
      \centering\small
      \begin{tabular}{lrr}
            \hline
            Host
                           & $S_h^{\rm ref}/S_{\mathrm{K_2YF_5}}^{\rm ref}$
                           & $C_{\mathrm{CR,ref}}^{(h)}
            /C_{\mathrm{CR,ref}}^{(\mathrm{K_2YF_5})}$                             \\
            \hline
            K$_2$YF$_5$    & 1.00                                           & 1.00 \\
            LiYF$_4$       & 2.12                                           & 0.70 \\
            KY$_3$F$_{10}$ & 2.25                                           & 3.81 \\
            \hline
      \end{tabular}
\end{table}

To compare the geometric contributions and fitted coupling parameters across
hosts, we pick a common reference distance, $r_0^{\rm ref}$, equal to the
shortest Y--Y separation in K$_2$YF$_5$, and fix the
distance-dependence exponent at $s=6$. For host $h$, define the
distance-weighted acceptor-site sum
\begin{equation}
      S_h^{\rm ref}
      = \sum_{j}
      \left(\frac{r_0^{\rm ref}}{r_j^{(h)}}\right)^6,
      \label{eq:common_reference_geometry}
\end{equation}
where $r_j^{(h)}$ is the distance from a donor to the $j$th possible
acceptor site in host $h$. The sum includes all sites within the 50~\AA\
cutoff used in the calculations.

The independently fitted $s=6$ coefficient for each host can also be
expressed at this common reference distance:
\begin{equation}
      C_{\mathrm{CR,ref}}^{(h)}
      = C_{\mathrm{CR}}^{(h)}
      \left(\frac{r_0^{(h)}}{r_0^{\rm ref}}\right)^6,
      \label{eq:common_reference_coefficient}
\end{equation}
where $r_0^{(h)}$ is the host's own shortest Y--Y separation. This conversion
expresses each fitted coefficient as the equivalent pair rate at
$r_0^{\rm ref}$; it does not involve refitting the data. The coefficients in
Table~\ref{tab:geometry} come from separate $s=6$ fits and are not the
minimum-RMS exponent coefficients in Table~\ref{tab:fits}.

For random, independent substitution with fractional Sm$^{3+}$ occupation $c$, the
average cross-relaxation rate across possible dopant arrangements is
\begin{equation}
      \left\langle W_{\mathrm{CR}}\right\rangle_{\mathrm{config},h}
      = c\,C_{\mathrm{CR,ref}}^{(h)} S_h^{\rm ref}.
      \label{eq:mean_cr_rate_geometry}
\end{equation}
The columns for the distance-weighted sum and coefficient in Table~\ref{tab:geometry} are each
normalised to the K$_2$YF$_5$ values. Thus, at the same occupation $c$,
their product gives the relative average cross-relaxation rate across
possible dopant arrangements.

The distance-weighted sums for LiYF$_4$ and KY$_3$F$_{10}$ are similar: both are
about twice the K$_2$YF$_5$ value. The independently fitted, reference-scaled
coefficient is similar for K$_2$YF$_5$ and LiYF$_4$, but is larger for
KY$_3$F$_{10}$. Combining the unrounded relative factors gives relative
average cross-relaxation rates across possible dopant arrangements of
approximately $1:1.48:8.59$ at equal Sm$^{3+}$ occupation.

The quantity
$cC_{\mathrm{CR,ref}}^{(h)}S_h^{\mathrm{ref}}$ is the arithmetic
mean cross-relaxation rate over all possible dopant arrangements. It is
not the same as the effective rate
$W_{\mathrm{CR,eff}}=1/\tau_{\mathrm{avg}}-W_\mathrm{R}$, which is
derived from the mean lifetime. This is because the decay is
non-exponential: arrangements with different acceptor occupations have
different rates, and slow-decaying arrangements contribute more strongly
to the mean lifetime.

The distance-weighted acceptor-site sums for LiYF$_4$ and
KY$_3$F$_{10}$ are similar, even though KY$_3$F$_{10}$ has more Y
sites within 4.5~\AA. The much larger arithmetic mean rate for
KY$_3$F$_{10}$ therefore arises mainly from its larger fitted coupling,
rather than from the number of nearby sites alone.

\clearpage

\subsubsection{Comparison with continuum models}

\begin{figure}
      \centering
      \begin{minipage}[t]{0.48\textwidth}
            \textbf{(a)}\par
            \includegraphics[width=\linewidth]{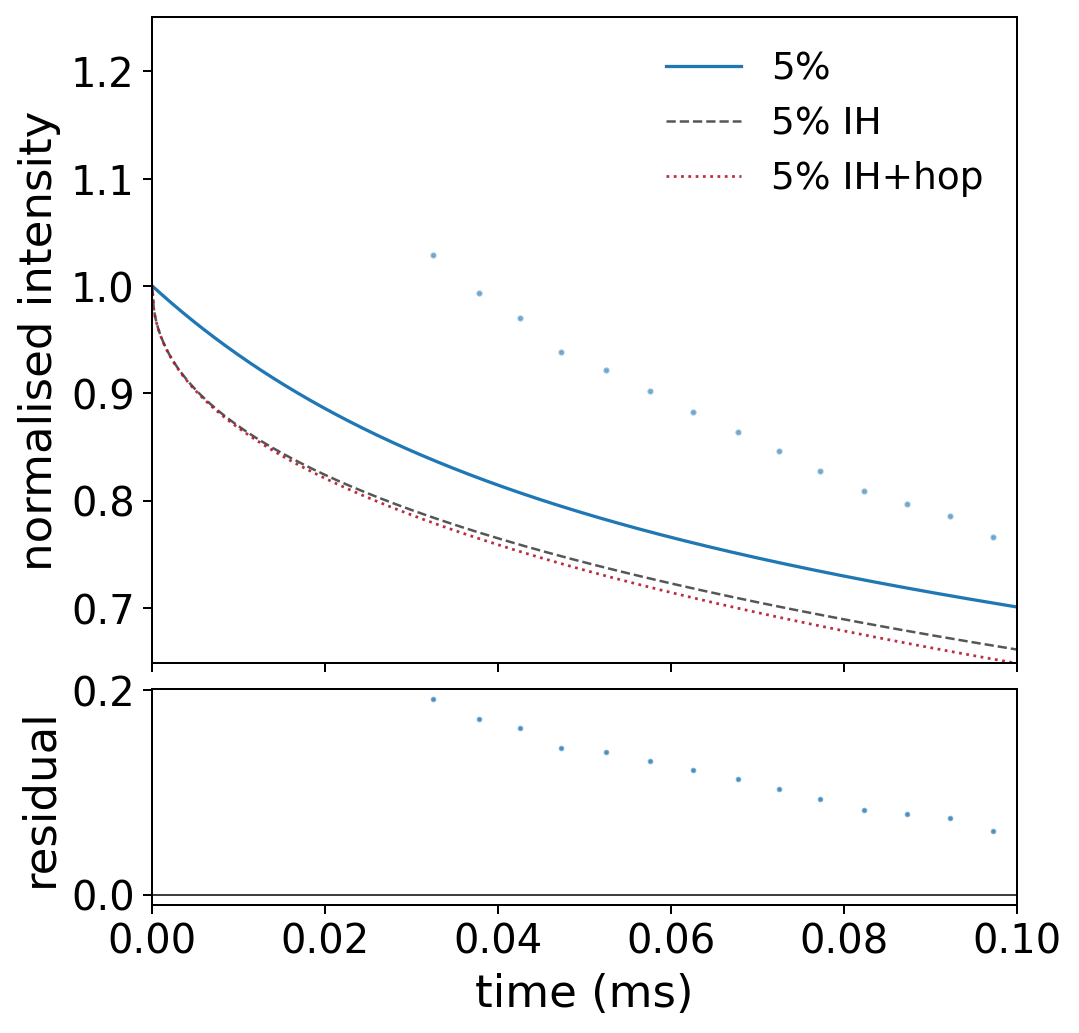}
      \end{minipage}\hfill
      \begin{minipage}[t]{0.48\textwidth}
            \textbf{(b)}\par
            \includegraphics[width=\linewidth]{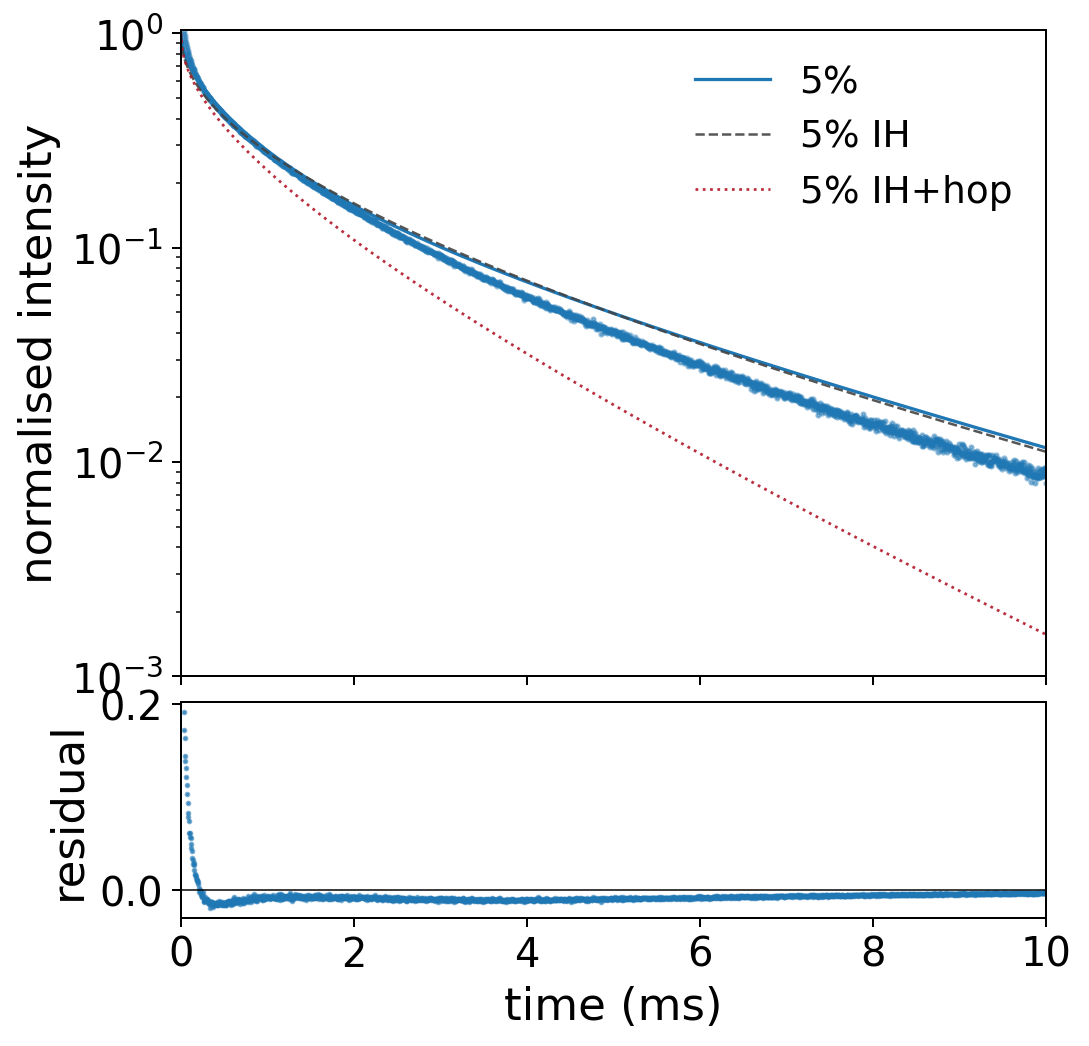}
      \end{minipage}
      \caption{Illustrative comparison of the configuration model, IH model,
            and IH-plus-hopping curve for nominal 5~mol\% Sm$^{3+}$ in LiYF$_4$:
            (a) short-time and (b) full-time windows. Curves before 30~$\mu$s are
            extrapolations beyond the fit window. The hopping curve uses the fitted
            $s=6$ $C_{\mathrm{CR}}$ as the donor--donor coupling parameter in the
            continuum hopping expression.}
      \label{fig:IH-hop}
\end{figure}

\begin{table}
      \caption{Selected IH and IH-plus-hopping fits to the 1--5~mol\% traces for three fit-start times. For each host, model, and fit start, the selected exponent minimises RMS over $s=6$--10 in steps of 0.5.
            For the later fit-start tests, data before the stated start time were excluded without renormalising the remaining trace;
            the original end times were retained.
            RMS values across fit starts are not directly comparable because
                  different sets of data points are included.
            $H_5$ is the fitted additional rate at 5~mol\% Sm$^{3+}$; a dash indicates that it is not a parameter of the IH model. These independently fitted models differ from the illustrative curves in Fig.~\ref{fig:IH-hop}.}\label{tab:continuum-fits}
      \centering\small
      \begin{tabular}{llrrrrrr}
            \hline
            Host           & Model  & Fit start ($\mu$s) & $s$  & $C_{\mathrm{CR}}$ (s$^{-1}$) & $W_R$ (s$^{-1}$) & $H_5$ (s$^{-1}$) & RMS      \\
            \hline
            K$_2$YF$_5$    & IH     & 30                 & 10.0 & $3.080\times10^6$            & 173.9            & --               & 0.008565 \\
                           &        & 100                & 10.0 & $2.472\times10^6$            & 176.7            & --               & 0.007720 \\
                           &        & 300                & 10.0 & $1.423\times10^6$            & 182.0            & --               & 0.005383 \\
                           & IH+hop & 30                 & 10.0 & $3.080\times10^6$            & 173.9            & 0.0              & 0.008565 \\
                           &        & 100                & 10.0 & $2.472\times10^6$            & 176.7            & 0.0              & 0.007720 \\
                           &        & 300                & 10.0 & $1.423\times10^6$            & 182.0            & 0.0              & 0.005383 \\[3pt]
            LiYF$_4$       & IH     & 30                 & 7.5  & $9.500\times10^4$            & 114.1            & --               & 0.008973 \\
                           &        & 100                & 6.5  & $2.947\times10^4$            & 110.9            & --               & 0.007682 \\
                           &        & 300                & 6.5  & $2.856\times10^4$            & 112.2            & --               & 0.006486 \\
                           & IH+hop & 30                 & 10.0 & $7.771\times10^5$            & 123.6            & 127.9            & 0.007074 \\
                           &        & 100                & 10.0 & $7.039\times10^5$            & 124.8            & 132.7            & 0.006183 \\
                           &        & 300                & 10.0 & $7.334\times10^5$            & 125.0            & 125.8            & 0.005558 \\[3pt]
            KY$_3$F$_{10}$ & IH     & 30                 & 8.5  & $1.270\times10^6$            & 156.0            & --               & 0.003564 \\
                           &        & 100                & 8.5  & $1.268\times10^6$            & 155.2            & --               & 0.002988 \\
                           &        & 300                & 9.0  & $2.467\times10^6$            & 156.6            & --               & 0.002511 \\
                           & IH+hop & 30                 & 8.5  & $1.270\times10^6$            & 156.0            & 0.0              & 0.003564 \\
                           &        & 100                & 8.5  & $1.268\times10^6$            & 155.2            & 0.0              & 0.002988 \\
                           &        & 300                & 9.0  & $2.467\times10^6$            & 156.6            & 0.0              & 0.002511 \\
            \hline
      \end{tabular}
\end{table}

Figure~\ref{fig:IH-hop} compares illustrative configuration and continuum-model curves for LiYF$_4$. The IH curve is similar to the configuration-model curve over much of the measured time range, although the models differ more clearly at short times. This similarity shows that the resolved decay can often be described by either a discrete-site model or a continuum approximation, despite their different treatments of the acceptor distribution.

The illustrative hopping curve in Figure~\ref{fig:IH-hop} is distinct from the independently optimised IH-plus-hopping fits discussed below. For the illustrative curve, the donor--donor coefficient is set equal to the fitted $s=6$ cross-relaxation coefficient to show the possible size of a hopping contribution. In the independent fits, $H_{c_0}$ is an adjustable parameter.

Joint fits using the IH and IH-plus-hopping models are summarised in Table~\ref{tab:continuum-fits}. The continuum models give RMS values that are comparable to, and in several cases lower than, those of the configuration model. For LiYF$_4$, the IH-plus-hopping model gives the lowest RMS at all three fit starts. At the 30~$\mu$s fit start, the RMS values are 0.007074 for IH plus hopping, 0.008973 for IH, and 0.009627 for the configuration model. The minimum for the hopping model occurs at $s=10$, the upper boundary of the scanned range. For K$_2$YF$_5$ and KY$_3$F$_{10}$, the fitted hopping rate is zero at all three fit starts, so adding the hopping term does not improve the IH fit.

The good continuum fits show that the resolved decay curves do not uniquely favour the discrete configuration model.
In particular, the data recorded after the fit-start time may not retain enough information about the fastest components associated with near-site occupation to distinguish clearly between discrete and continuum descriptions.
The advantage of the configuration model is therefore not a consistently lower RMS, but its explicit connection between the crystal structure, the possible acceptor sites, and the distribution of transfer rates.

The RMS values provide a useful comparison of how closely each model follows the data. However, the models have different numbers of adjustable parameters, so a lower RMS does not by itself establish that one model gives a better physical description. The continuum and configuration fits should therefore be viewed as alternative descriptions of the resolved decay rather than as a definitive test of the underlying transfer mechanism.

\clearpage

\subsubsection{Derived quantities}

\begin{figure}
      \centering
      \begin{minipage}[t]{0.48\textwidth}
            \textbf{(a)}\par
            \includegraphics[width=\linewidth]{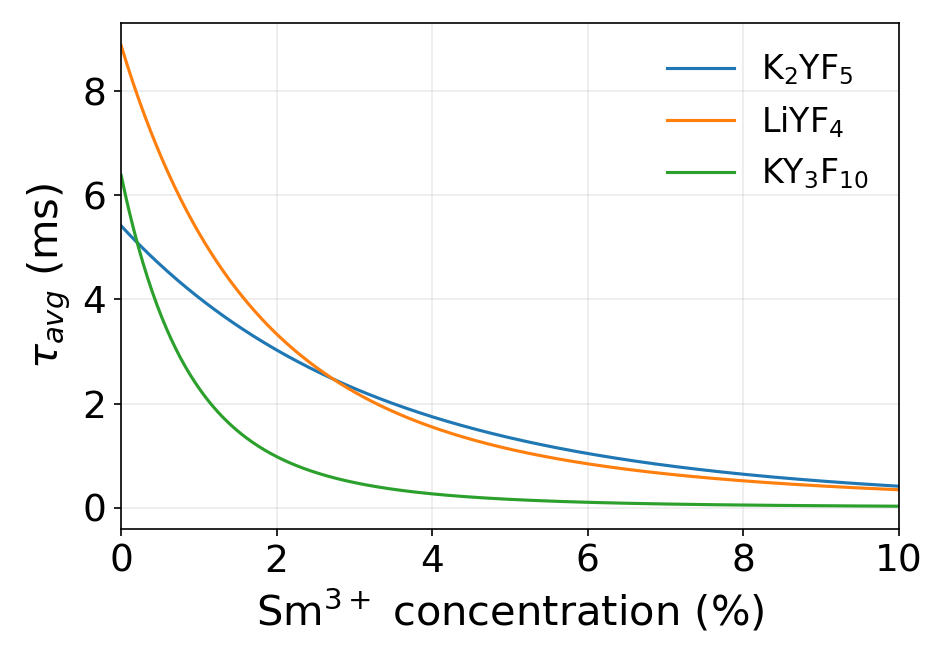}
      \end{minipage}\hfill
      \begin{minipage}[t]{0.48\textwidth}
            \textbf{(b)}\par
            \includegraphics[width=\linewidth]{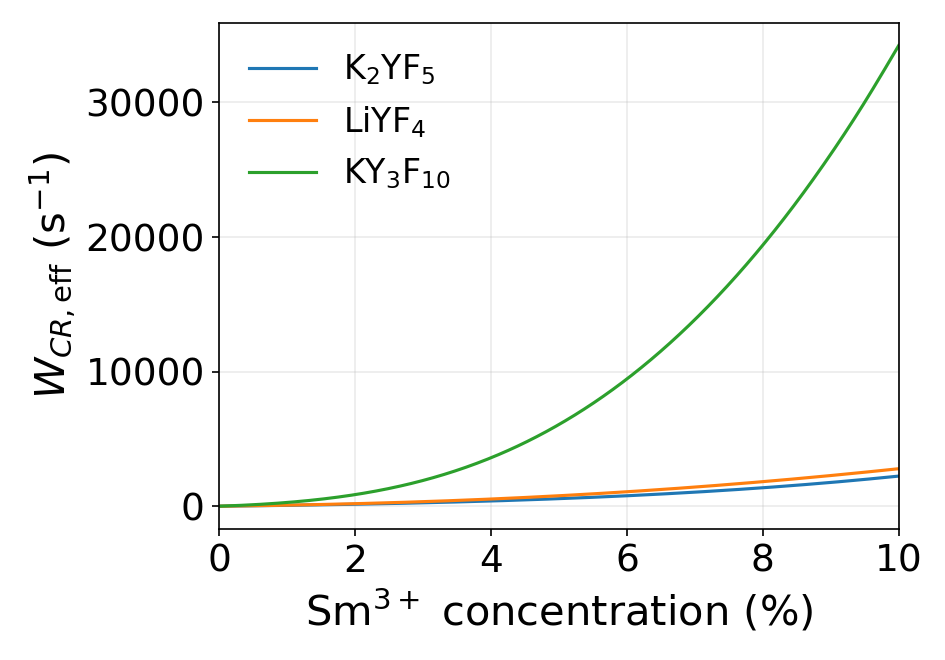}
      \end{minipage}\par
      \begin{minipage}[t]{0.48\textwidth}
            \textbf{(c)}\par
            \includegraphics[width=\linewidth]{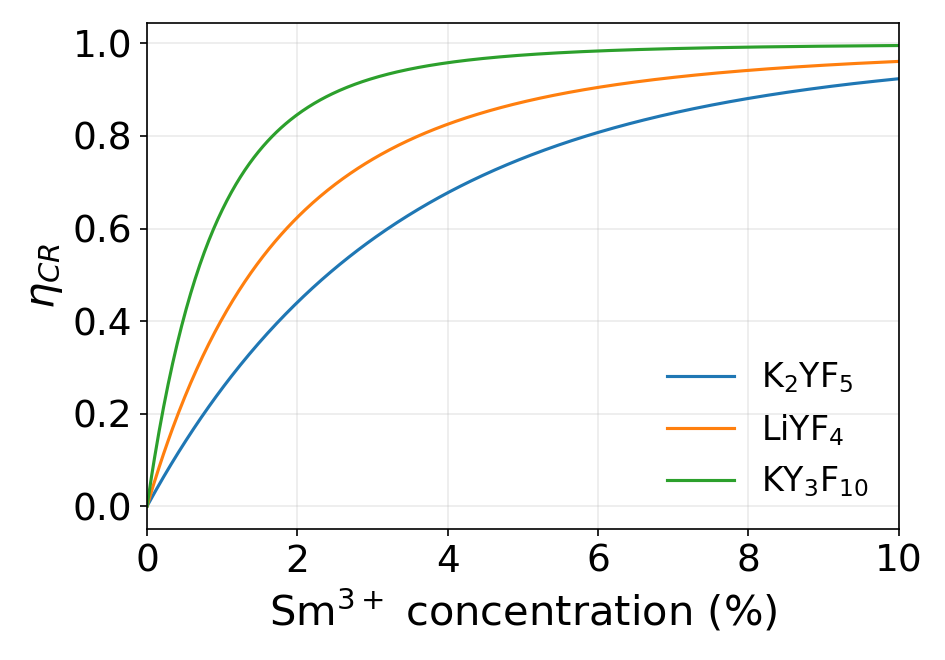}
      \end{minipage}\hfill
      \begin{minipage}[t]{0.48\textwidth}
            \textbf{(d)}\par
            \includegraphics[width=\linewidth]{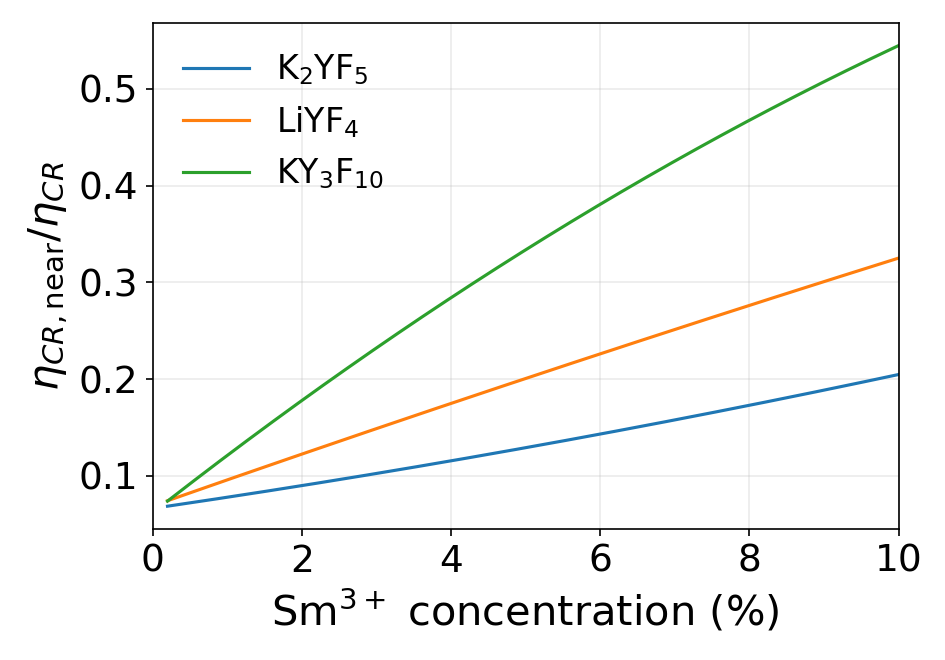}
      \end{minipage}
      \caption{(a) Model mean lifetime, (b) lifetime-derived effective
            cross-relaxation rate, (c) cross-relaxation efficiency, and (d)
            near-site contribution to the efficiency, calculated using the
            30~$\mu$s fit-start parameters in Table~\ref{tab:fits}. Concentrations are model
            inputs, not independently measured compositions. The first three curves
            interpolate calculated points; the ratio is a quadratic smoothing of
            calculated points and excludes zero concentration, where it is
            undefined. For KY$_3$F$_{10}$, all eight sites within 4.5~\AA\
            contribute to the near-site quantity.}
      \label{fig:derived}\label{fig:Average_rate}
\end{figure}

Figure~\ref{fig:Average_rate}(a)--(d) shows the mean lifetime
$\tau_\mathrm{avg}$, lifetime-derived effective cross-relaxation rate
$W_\mathrm{CR,eff}$, cross-relaxation efficiency $\eta_\mathrm{CR}$, and
near-site contribution $\eta_\mathrm{CR,near}/\eta_\mathrm{CR}$,
respectively. These quantities are calculated using the 30~$\mu$s fit-start
parameters in Table~\ref{tab:fits} and the definitions in
Section~\ref{sec:theory}. For these selected fits, $\eta_\mathrm{CR}$
provides a basis for comparing model-predicted cross-relaxation across
hosts; sensitivity to the assumed distance exponent must be assessed from
the exponent scans.

As the Sm$^{3+}$ concentration increases, the mean lifetime decreases and
$W_\mathrm{CR,eff}$ increases for all three materials. The near-site
contribution to the cross-relaxation efficiency also increases with
concentration, consistent with the increasing probability of an occupied
near site.

Only if the fitted $W_\mathrm{R}$ represents radiative decay alone and
all other non-radiative channels are absent does
$1-\eta_\mathrm{CR}$ equal the radiative quantum yield.
Accordingly, $1-\eta_\mathrm{CR}$ is the model-derived fraction of decays assigned to the configuration-independent baseline channel, not a measured luminescence quantum yield.

Repeating the analysis with 100 and 300~$\mu$s fit starts preserved the host ranking and the main near-site trends. At 5~mol\% Sm, the near-site fraction remained near 13--14\% for K$_2$YF$_5$, 19--20\% for LiYF$_4$, and 34\% for KY$_3$F$_{10}$. Absolute efficiencies varied with fit start, so these quantities are interpreted as model-derived estimates.

For LiYF$_4$, Ref.~\cite{Yamaga2012resonant} reports measured room-temperature quantum yields of 15\%, 12\%, and 1\% at nominal Sm$^{3+}$ concentrations of 1\%, 5\%, and 10\%, respectively. At the same input concentrations, the present model gives
baseline-survival estimates from $1-\eta_\mathrm{CR}$ of 60\%, 13\%, and 4\%. The values agree closely at 5\%, but differ at 1\% and 10\%.

For K$_2$YF$_5$, Ref.~\cite{khaidukov2021study} reports calculated room-temperature quantum yields of 96\% and 94\% at 5\% and 10\% Sm$^{3+}$, respectively. The corresponding
baseline-survival estimates from $1-\eta_\mathrm{CR}$ produced by the present model are much lower, at 25\% and 8\%.

These comparisons should be treated with caution because the earlier studies used different temperatures and may also differ in excitation conditions, sample form, actual Sm$^{3+}$ concentration, and treatment of non-radiative processes. Surface quenching, defects, and energy migration may also affect the yield but are not included explicitly in the present model. These differences may explain some of the disagreement, but the particularly large discrepancy for K$_2$YF$_5$ cannot be resolved from the available information. Therefore, the model is useful for comparing cross-relaxation trends, but does not provide reliable predictions of absolute quantum yields.

\clearpage

\section{Conclusions}

This work shows that the cross-relaxation dynamics of the present Sm$^{3+}$-doped fluoride materials are consistent with the influence of crystal structure on dopant separations and near-site arrangements. Time-resolved fluorescence measurements and a statistical model of donor--acceptor arrangements provide a consistent description of decay dynamics across three structurally distinct materials.

The analysis shows that the host dependence of the measured decay
reflects both the lattice distribution of possible acceptor sites and
host-dependent fitted effective coupling strengths. In the common-
reference $s=6$ comparison, LiYF$_4$ and KY$_3$F$_{10}$ have similar
distance-weighted acceptor-site sums, while KY$_3$F$_{10}$ has a
substantially larger fitted effective coupling. Near-site count alone is
therefore not sufficient
to explain the host dependence.

For the 30~$\mu$s fit start, the minimum-RMS effective exponents are
$s=9.5$, 6.5, and 8.0 for K$_2$YF$_5$, LiYF$_4$, and
KY$_3$F$_{10}$, respectively. However, the selected values for
LiYF$_4$ and KY$_3$F$_{10}$ shift substantially when later fit starts
are used, and several minima occur at the upper boundary of the scanned
range.
The fitted exponents depend on the chosen fit window and should not be taken as definitive evidence for a particular multipolar interaction.

The configuration and continuum models also give comparable fits to the resolved decay, with the continuum models giving a lower RMS in some cases. The present data therefore do not clearly distinguish between discrete-site and continuum descriptions of the transfer. The configuration approach remains useful because it connects the decay directly to the possible acceptor sites in each crystal structure.

The model indicates that occupied near sites contribute rapid
pair-transfer components that lie largely before the resolved fit
window, while the resolved millisecond-timescale decay is dominated by
the more prevalent arrangements without occupied near
sites. Simplifying assumptions, including independent random
occupation, isotropic pair transfer, ideal host structures, and the
neglect of explicit migration, limit quantitative interpretation. In
addition, differences in particle size and possible surface-related
quenching may contribute to the apparent host dependence of the fitted
parameters.

Configuration-based models have been applied to energy transfer in a range of systems~\cite{Rabouw2014photonic,Mangnus2021}. The present approach can be used for other lanthanide ions when the dopant sites and relevant energy-transfer processes can be specified. The model would need to be extended for systems with significant energy migration, non-random dopant distributions, multiple emitting sites, or distinct surface populations.

The configuration framework provides a practical route for relating energy-transfer dynamics to crystal structure and offers complementary physical insight that is not readily accessible using conventional continuum models.

\section*{Acknowledgements}

The authors gratefully acknowledge the technical support provided by Mr.\ Stephen Hemmingson, Mr.\ Robert Thirkettle, Mr.\ Graeme MacDonald, Mr.\ Matthew Pannell, Mr.\ Andy Leslie, Mr.\ Shaun Mucalo, and Dr.\ Matthew Polson.
P.C.\ gratefully acknowledges the Royal Thai Government for the Ph.D.\ scholarship awarded through the Development and Promotion of Science and Technology Talents Project.

\bibliographystyle{elsarticle-num}
\bibliography{ET_references.bib}

\end{document}